%% file: main.tex
\RequirePackage{fix-cm}
\documentclass[twocolumn,epjc3]{svjour3}  
\usepackage{newtxtext,newtxmath} 
\RequirePackage{graphicx}
\RequirePackage{subfigure}
\RequirePackage{rotating}
\RequirePackage{pdflscape}
\RequirePackage{color}
\usepackage{mathtools}
\usepackage{extarrows}
\usepackage{bm}
\RequirePackage{latexsym}
\RequirePackage{xspace}
\RequirePackage[numbers,sort&compress]{natbib}
\RequirePackage[colorlinks,citecolor=blue,urlcolor=blue,linkcolor=blue]{hyperref}
\usepackage{amsmath,amsfonts,bm}
\usepackage{wasysym}
\usepackage{verbatim}
\usepackage{color}
\usepackage{lineno}
\usepackage[dvipsnames,svgnames,table]{xcolor}	
\usepackage{soul}
\usepackage[nottoc, notlof, notlot]{tocbibind} 

\usepackage{acronym}
\usepackage{xcolor}

\journalname{Eur. Phys. J. C}

\begin{document}

\include{commands}

\title{Study of the detector response of Li$_2$$^{100}$MoO$_4$ cryogenic calorimeters for $0\nu\beta\beta$ with a $^{56}$Co calibration campaign in CUPID-Mo}

\author{
C.~Augier\thanksref{IPNL}\and
A.~S.~Barabash\thanksref{ITEP}\and
F.~Bellini\thanksref{Sapienza,INFN-Roma}\and
G.~Benato\thanksref{GSSI, LNGS}\and
M.~Beretta\thanksref{Milano, INFN-Milano}\and
L.~Berg\'e\thanksref{IJCLab}\and
J.~Billard\thanksref{IPNL}\and 
Yu.~A.~Borovlev\thanksref{NIIC}\and
L.~Cardani\thanksref{INFN-Roma}\and
N.~Casali\thanksref{INFN-Roma}\and
A.~Cazes\thanksref{IPNL}\and
E.~Celi\thanksref{GSSI, LNGS, fn3}\and
M.~Chapellier\thanksref{IJCLab}\and 
D.~Chiesa\thanksref{Milano,INFN-Milano}\and
I.~Dafinei\thanksref{INFN-Roma}\and 
F.~A.~Danevich\thanksref{KINR,IEAP}\and
M.~De~Jesus\thanksref{IPNL}\and
P.~de~Marcillac\thanksref{IJCLab}\and
T.~Dixon\thanksref{IJCLab,e1,fn0}\and
L.~Dumoulin\thanksref{IJCLab}\and
K.~Eitel\thanksref{KIT-IK}\and 
F.~Ferri\thanksref{CEA-IRFU}\and
B.~K.~Fujikawa\thanksref{LBNLNSD}\and
J.~Gascon\thanksref{IPNL}\and
L.~Gironi\thanksref{Milano,INFN-Milano}\and
A.~Giuliani\thanksref{IJCLab}\and
V.~D.~Grigorieva\thanksref{NIIC}\and 
D.~L.~Helis\thanksref{GSSI, LNGS}\and
L.~Imbert\thanksref{IJCLab,fn1}\and
A.~Juillard\thanksref{IPNL}\and
H.~Khalife\thanksref{CEA-IRFU, IJCLab}\and 
M.~Kleifges\thanksref{KIT-IPE}\and 
V.~V.~Kobychev\thanksref{KINR}\and
Yu.~G.~Kolomensky\thanksref{UCB,LBNLNSD}\and
S.~I.~Konovalov\thanksref{ITEP}\and 
P.~Loaiza\thanksref{IJCLab}\and
L.~Ma\thanksref{Fudan}\and
E.~P.~Makarov\thanksref{NIIC}\and
L.~Marini\thanksref{GSSI, UCB}\and 
S.~Marnieros\thanksref{IJCLab}\and
X.-F.~Navick\thanksref{CEA-IRFU}\and
C.~Nones\thanksref{CEA-IRFU}\and
E.B.~Norman\thanksref{UCBNE}\and
E.~Olivieri\thanksref{IJCLab}\and
L.~Pagnanini\thanksref{GSSI,LNGS}\and
L.~Pattavina\thanksref{Milano, INFN-Milano}\and 
M.~Pavan\thanksref{Milano,INFN-Milano}\and
H.~Peng\thanksref{USTC}\and
G.~Pessina\thanksref{INFN-Milano}\and
S.~Pirro\thanksref{LNGS}\and
D.~V.~Poda\thanksref{IJCLab}\and
O.~G.~Polischuk\thanksref{KINR}\and 
E.~Previtali\thanksref{Milano,INFN-Milano}\and
A.~Rojas\thanksref{LSM}\and 
S.~Rozov\thanksref{JINR}\and 
J.A.~Scarpaci\thanksref{IJCLab}\and
B.~Schmidt\thanksref{CEA-IRFU,e2}\and
Y.~Shen\thanksref{Fudan}\and 
V.~N.~Shlegel\thanksref{NIIC}\and
V.~Singh\thanksref{UCB, fn4}\and 
C.~Tomei\thanksref{INFN-Roma}\and
V.~I.~Tretyak\thanksref{KINR,IEAP}\and 
V.~I.~Umatov\thanksref{ITEP}\and
M.~Vel\'azquez\thanksref{UGA}\and
B.~Welliver\thanksref{UCB, fn4}\and 
L.~Winslow\thanksref{MIT}\and
M.~Xue\thanksref{USTC}\and
E.~Yakushev\thanksref{JINR}\and
M.~Zarytskyy\thanksref{KINR}\and
A.~S.~Zolotarova\thanksref{CEA-IRFU}
}

\institute{Universit\'{e} Lyon 1, CNRS/IN2P3, IP2I-Lyon, F-69622, Villeurbanne, France  \label{IPNL} \and
National Research Centre Kurchatov Institute, Kurchatov Complex of Theoretical and Experimental Physics, 117218 Moscow, Russia \label{ITEP} \and 
Dipartimento di Fisica, Sapienza Universit\`a di Roma, P.le Aldo Moro 2, I-00185, Rome, Italy \label{Sapienza} \and 
INFN, Sezione di Roma Tor Vergata, Via della Ricerca Scientifica 1, I-00133, Rome, Italy \label{INFN-Roma} \and
Gran Sasso Science Institute, L'Aquila I-67100, Italy \label{GSSI} \and 
INFN, Laboratori Nazionali del Gran Sasso, I-67100 Assergi (AQ), Italy \label{LNGS} \and
Dipartimento di Fisica, Universit\`{a} di Milano-Bicocca, I-20126 Milano, Italy \label{Milano} \and 
INFN, Sezione di Milano-Bicocca, I-20126 Milano, Italy \label{INFN-Milano} \and 
Universit\'{e} Paris-Saclay, CNRS/IN2P3, IJCLab, 91405 Orsay, France \label{IJCLab} \and
Nikolaev Institute of Inorganic Chemistry, 630090 Novosibirsk, Russia \label{NIIC} \and
Institute for Nuclear Research of NASU, 03028 Kyiv, Ukraine \label{KINR} \and 
Institute of Experimental and Applied Physics, Czech Technical University  in Prague, 11000 Prague, Czech Republic  \label{IEAP} \and
Institute for Astroparticle Physics, Karlsruhe Institute of Technology, 76021 Karlsruhe, Germany \label{KIT-IK} \and
IRFU, CEA, Universit\'{e} Paris-Saclay, F-91191 Gif-sur-Yvette, France  \label{CEA-IRFU} \and
Nuclear Science Division, Lawrence Berkeley National Laboratory, Berkeley, California 94720, USA \label{LBNLNSD} \and
Institute for Data Processing and Electronics, Karlsruhe Institute of Technology, 76021 Karlsruhe, Germany \label{KIT-IPE} \and
Department of Physics, University of California, Berkeley, California 94720, USA \label{UCB} \and
Key Laboratory of Nuclear Physics and Ion-beam Application (MOE), Fudan University, Shanghai 200433, PR China \label{Fudan} \and
Department of Nuclear Engineering, University of California, Berkeley, California 94720, USA \label{UCBNE} \and
Department of Modern Physics, University of Science and Technology of China, Hefei 230027, PR China \label{USTC} \and
LSM, Laboratoire Souterrain de Modane, 73500 Modane, France \label{LSM} \and
Laboratory of Nuclear Problems, JINR, 141980 Dubna, Moscow region, Russia \label{JINR} \and
Univ.~Grenoble Alpes, CNRS, Grenoble INP (Insttitute of Engineering Univ. Grenoble Alpes), SIMAP, 38000 Grenoble, France \label{UGA} \and 
Massachusetts Institute of Technology, Cambridge, MA 02139, USA \label{MIT} 
}
\thankstext{e1}{e-mail: toby.dixon.23@ucl.ac.uk}
\thankstext{e2}{e-mail: benjamin.schmidt@cea.fr}
\thankstext{fn3}{Now at Northwestern University, Evanston, USA}
\thankstext{fn0}{Now at University College London, London, UK}
\thankstext{fn1}{Now at INFN Sezione di Milano-Bicocca, Milano, Italy}
\thankstext{fn4}{Now at PsiQuantum, Palo Alto, California, USA}


\date{Received: date / Accepted: date}

\maketitle

\begin{abstract}
   CUPID-Mo was a \onbb decay experiment employing lithium molybdate scintillating bolometers enriched in $^{100}$Mo. With a $Q_{\beta\beta}$ value of 3034 keV, the expected $0\nu\beta\beta$ peak is above most $\gamma$ transitions from natural radioactivity. While this is advantageous to reduce the experimental background, it poses a problem for detector calibration. To overcome this, CUPID-Mo made a calibration measurement with a $^{56}$Co source which emits several $\gamma$ quanta above 3~MeV. In this paper we describe the results of this calibration. We study the energy resolution and energy scale bias using $\gamma$ transitions with $E>3$~MeV, validating the analysis methodology of the \onbb analysis and constraining associated systematic uncertainties. 
   In addition, the difference in calibration and energy resolution between $\gamma$ full absorption and double escape peaks was investigated. We find a statistically significant shift for the energy reconstruction of double escape peak positions of ($-0.65\pm 0.18$)\, keV. These events share the topological feature of having a very localized single-site interaction with $0\nu\beta\beta$ decay events, but may have a position more biased towards the surfaces of the crystals. Possible causes of this discrepancy are discussed and we recommend to consider this bias as a systematic uncertainty on the \onbb peak position until it is fully understood.
\end{abstract}

\section{Introduction}

Since the discovery of neutrino oscillations \cite{SuperK_oscc, SNO_oscc} it is known that neutrinos have mass. However, the nature of this mass and its absolute value are still unknown.
As neutral leptons, neutrinos are the only particles in the Standard Model that can be either Dirac or Majorana particles. In the latter case their Majorana nature (as a particle that is its own anti-particle) gives rise to a potential, as of yet unobserved process: neutrinoless double beta decay $(0\nu\beta\beta)$ \cite{0v_rev1,0v_rev2,0v_rev3}. In this decay, two neutrons are transformed into two protons with the emission of two electrons. Observation of $0\nu\beta\beta$ would provide clear evidence of Lepton Number violation and therefore beyond Standard Model physics. Assuming the observed process is driven by the mass-term of the light neutrino \cite{Benato:2015,light,weinberg}, it would also give an insight to the absolute scale of neutrino masses.

The minimal experimental signature of $0\nu\beta\beta$ decay is a mono-energetic peak in the summed electron energy at the $Q_{\beta\beta}$ value of the transition broadened only by the detector energy resolution. 
Thus, detector calibration, in particular a precise knowledge of the energy scale and the energy resolution for events in the region of interest (ROI), is critical for $0\nu\beta\beta$ decay experiments. 

To reduce the background for $0\nu\beta\beta$ decay it is advantageous to select a target nucleus with a high $Q_{\beta\beta}$ value. The $Q_{\beta\beta}$ value of $^{100}$Mo ($3034$ keV \cite{Rahaman:2008}) is above the prominent $\gamma$ peak of $^{208}$Tl at 2615 keV. However, this choice poses a challenge for detector calibration since most $\gamma$-ray transitions from the standard long-lived calibration sources, such as $^{232}$Th or $^{238}$U \cite{GERDA_cal,CUORE1ton,CUPID_Mo_instrument}, are below $Q_{\beta\beta}$. This induces an extrapolation uncertainty in predicting the response of the detector at $Q_{\beta\beta}$. For instance, the energy resolution of cryogenic calorimeters is known to increase with energy \cite{CUORE1ton,CUPIDMo_0v,JonThesis}. 
The functional form used to describe this increasing energy resolution is typically based on an ad-hoc parametrization and therefore introduces a systematic uncertainty in the predicted resolution at $Q_{\beta\beta}$.  The experimental investigation of this effect is hence an important measurement for the completed CUPID-Mo experiment as well as for the use of cryogenic Li$_2$$^{100}$MoO$_4$ (LMO) calorimeters in upcoming and planned experiments like CROSS \cite{Cross:2020, Auguste:2026}, AMoRE \cite{AMoRE:2025, AMoRE2:2025} and CUPID \cite{CUPID:2025, CUPID_CDR}.

In addition, the detector is typically calibrated using full absorption peaks from mono-energetic $\gamma$ quanta, where the energy is deposited by one or more spatially separated electrons. However, the $0\nu\beta\beta$ signal consists of a localized emission of two electrons. 
A possible difference in detector response with respect to these event types could shift the expected energy of the $0\nu\beta\beta$ decay peak. In particular at higher energies of few MeV, $\gamma$ full energy peaks (FEPs) typically consist of events where energy is deposited by individual electrons in multiple locations from Compton scattering followed by a photoabsorption event within the same detector. 
One way to study and constrain this topological difference are $\gamma$ escape peak events coming from pair-production interactions. The double escape peak (DEP) is caused by events where an e$^+$e$^-$ pair production is followed by e$^+$ annihilation into two 511 keV $\gamma$ quanta, both of which escape the detector.
The kinetic energy is deposited by the $\beta$ particles locally, with topology very similar to $0\nu\beta\beta$ decay. 
However, unlike \onbb events, which are homogenously emitted within the detector, these DEP events are expected to show a bias towards the surfaces of the detector volume to facilitate the escape of the two 511~keV  $\gamma$'s \cite{Comellato:2023}.
Due to the low density of \lmo (3.07 g/cm$^3$ for natural Mo \cite{Spitsyn:1951}) and the limited mass of the detectors employed in this study ($\sim$210 g each), this is expected to be less important, but follow up investigations with different crystal sizes would be valuable to disentangle a potential detector response difference from surface vs bulk events as opposed to multi-site (FEP-like) and single-site, double-electron-like events (\onbb, DEP).

A source emitting multiple high energy $\gamma$ rays is advantageous to increase the probability of escape peak events with energy close to $Q_{\beta\beta}$, and to obtain multiple escape peaks with different energies.
$^{56}$Co is one possible calibration source with several $\gamma$ transitions above 3 MeV \cite{Co56}. In this paper we describe the design, production, and results obtained from a $^{56}$Co calibration of the CUPID-Mo experiment. 
In Sect. \ref{exp}, we summarize the CUPID-Mo experimental design.
Section \ref{source} describes the design of the calibration campaign based on a set of {\sc Geant4} Monte Carlo (MC) simulations as well as the production of the $^{56}$Co source. 
Section \ref{data} covers the collection and processing of the data. 
Section \ref{results} is devoted to an investigation of the energy dependence of both the calibration and the resolution scaling functions and to an analysis of the energy reconstruction of DEP events. Finally, we discuss the interpretation of these results in Sect. \ref{discuss}.

\begin{figure}
    \centering
    \includegraphics[width=0.48\textwidth]{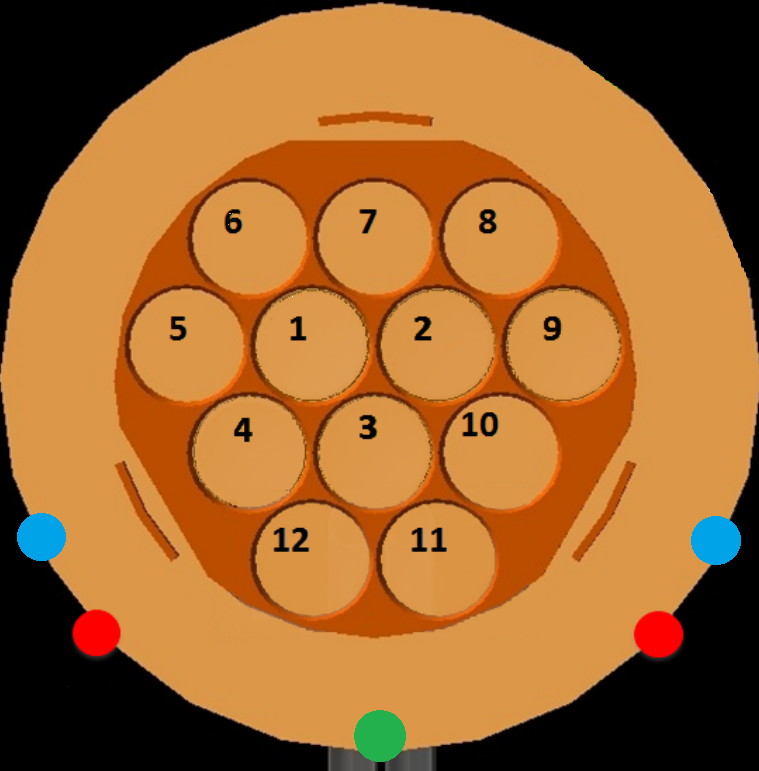}
    \caption{Schematic showing the CUPID-Mo detectors (in towers 4, 3, 10, 12 and 11) and the possible position of the $^{56}$Co sources. Three possibilities were considered, shown in green, red and blue corresponding to designs (1), (2), (3) from the text, respectively. The final chosen configuration is (3).
    }
    \label{options}
\end{figure}

\begin{figure}
    \centering
    \includegraphics[width=0.45\textwidth]{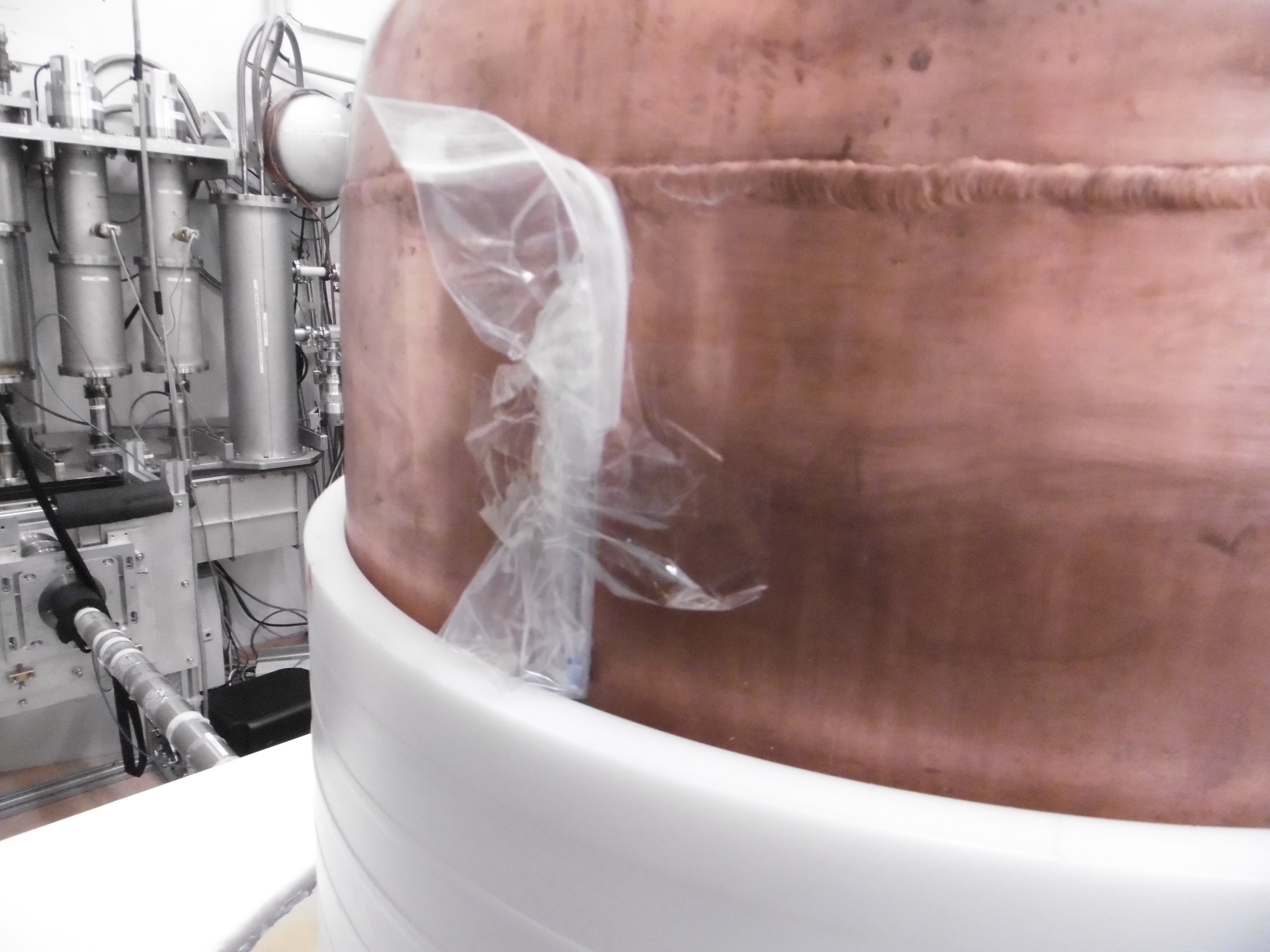}
    \caption{Position of one of the $^{56}$Co sources used to calibrate the CUPID-Mo experiment (shown in the clear plastic) on the outer shield of the EDELWEISS cryostat. (Gifford-McMahon cryocoolers of the facility are seen on the back.)}
    \label{Co56_pos}
\end{figure}

\section{Experiment}
\label{exp}

CUPID-Mo \cite{CUPID_Mo_instrument} was a demonstrator experiment for CUPID \cite{CUPID_CDR}, a next generation $0\nu\beta\beta$ decay experiment. It consisted of an array of 20 LMO cryogenic calorimeters and 20 germanium light detectors (LDs) for particle identification. 
Each LMO calorimeter was contained in a module consisting of an LMO crystal, a Ge LD, a copper holder and PTFE (polytetrafluoroethylene) clamps. The heat signals from both LMOs and LDs were read out using Neutron Transmutation Doped (NTD) Ge thermistors \cite{Haller:1984}. These modules were arranged into 5 towers of 4 modules each and mounted in the EDELWEISS-III cryogenic facility alongside of EDELWEISS Ge detectors for dark matter searches \cite{EDELWEISS_perf}, in the Laboratoire Souterrain de Modane (LSM) in France. 

CUPID-Mo took data in 2019 -- 2020 and collected a total exposure of 2.71 kg-yr of LMO (1.47 kg-yr of $^{100}$Mo exposure). It obtained performance close to the CUPID goals \cite{CUPID:2025}, demonstrating a highly efficient discrimination of the $\alpha$ particle background and excellent detector stability and resolutions. It provided a limit on $0\nu\beta\beta$ decay in $^{100}$Mo of $T_{1/2}~>~1.8\times~10^{24}$~yrs (90\% c.i.) \cite{CUPIDMo_0v} and a precise measurement of the $2\nu\beta\beta$ decay half-life and spectrum \cite{CUPIDMo_2v} allowing to set limits on other beyond Standard Model processes like Lorentz invariance violation and $0\nu\beta\beta$ decay with Majoron(s) emission \cite{Augier:2024cupidmoBSM}. It achieved the lowest background in a $0\nu\beta\beta$ decay experiment utilizing cryogenic calorimeters to date at a value of 2.7 $\times 10^{-3}$ \text{counts/keV/kg/yr} \cite{Bkg}.
At the end of the CUPID-Mo data taking we performed a 3-week-long calibration using a $^{56}$Co source to provide additional information on the detector response, particularly in the $0\nu\beta\beta$ decay ROI.

\section{Source design and production}
\label{source}

\subsection{General considerations}

Before producing the source we estimated its optimal activity. We aimed for a high counting rate of events in $\gamma$ peaks with energy above 3 MeV. However, one disadvantage of cryogenic calorimeters is a slow time response; our LMO detectors have decay times (90\% -- 30\%) of $\mathcal{O}(300)$ ms \cite{CUPID_Mo_instrument}. This means relatively long waveforms of 3\,s are employed in our analysis. Events with multiple pulses in one waveform are rejected, since they are expected to have a biased energy reconstruction. 
Therefore, a source with too high activity will lead to a lower rate of non-pileup events. The probability to observe (exactly) one event in a 3\,s window, and no overlap with another event in the adjacent 3\,s is:
\begin{equation}
    p(\text{no pileup}) = \text{Pois(}1,\mu\times 3 \ \mathrm{s})\times\text{Pois}(0,\mu\times 3 \ \mathrm{s}),
\end{equation}
where $\mu$ is the rate of events in Hz.
By maximizing this probability as a function of $\mu$, we estimate an optimal event rate (per detector) of $0.17$ Hz. Since a rate higher than this would introduce a significant fraction of pileup in the data, complicating the analysis, we chose 0.17 Hz as the maximum acceptable event rate which each detector should be equal to or less than.

\subsection{Monte Carlo simulations}

We performed {\sc Geant4} \cite{Geant4} Monte Carlo (MC) simulations of the $^{56}$Co calibration source in the CUPID-Mo experiment. These simulations were used to inform the choice of source activity to achieve the desired total event rate. They were also used to optimize the design by selecting a configuration with as uniform as possible counting rate across the detectors, and the highest possible geometric efficiency for high energy $\gamma$ peaks.  

These simulations were performed using the same software as the CUPID-Mo background model \cite{Bkg}. This {\sc Geant4} model accurately implements the CUPID-Mo detectors inside the EDELWEISS-III cryogenic setup \cite{EDELWEISS_perf}. 
For this study the geometry has been modified to include the $^{56}$Co sources (pure iron wire irradiated in a p-beam) modeled as iron cylinders with a length of 10 cm and a diameter of 1~mm. We planned to place the sources on the outside of the 300~K cryostat screen, as close to the detectors as possible but without opening the cryostat.
Prior to the deployment of the source, three possible designs were considered as shown in Fig.~\ref{options}:
\begin{enumerate}
    \item a single source placed between the towers, indicated in green;
    \item two sources placed on either side of the detector array, shown in red;
    \item the same two sources shifted to be behind the structural copper bars which support the detectors in the cryostat, shown in blue.
\end{enumerate}
We performed MC simulations of these three source positions. For each configuration the simulations allow us to estimate the correct source activity to achieve the desired event rate. This activity is chosen such that the highest single crystal total event rate is 0.17~Hz. It corresponds to an activity of 42, 64 and 102~Bq, respectively.
 
It was found that the first configuration leads to a large variation in the counting rates in the different detectors. Configurations (2) and (3) lead to a more uniform counting rate across the detector. In particular, the lowest single crystal event rates are 0.05, 0.08 and 0.10~Hz, respectively, for the three configurations.
Configuration (3) moderately suppresses the low-energy $\gamma$ rays and therefore the overall event rate compared to configuration (2), which allows to use a higher activity source. In particular, we aim for the highest statistics of events in  the 3.25 MeV $\gamma$ peak. The range of expected counting rates is 10--48, 14--45 and 19--40 events/week for the three configurations. Thus, configuration (3) was chosen for the measurement to achieve the most uniform event rate and maximize statistics in the high-energy $\gamma$ peaks. 
 
The position of the $^{56}$Co sources used in the simulation (as shown in Fig.~\ref{options} in blue) was compared to the final position used at LSM in Fig.~\ref{Co56_pos}. The actual source position was slightly different from the one in this MC simulation. Thus we reran simulations using this updated position, which was measured using laser position sensors. The updated simulations were used to benchmark our {\sc Geant4} software in terms of absolute agreement and signal efficiency in \cite{Bkg}.

\subsection{Source production}

The source production was achieved by irradiating a pure Fe wire in a $\sim$20 MeV proton beam at the 88-inch cyclotron at the Lawrence Berkeley National Laboratory, LBNL. The $^{56}$Co is produced via the reaction $^{56}$Fe(p,n)$^{56}$Co. The relatively short half-life of $^{56}$Co of 77 days \cite{Co56_T12} means it is necessary to produce a source with a higher than desired activity at the irradiation date. Based on our MC simulations, at the time of the calibration measurement around 50 days after the source irradiation, we aimed to achieve a nominal source activity of 102 Bq in two sources of 51 Bq each.
 
To achieve this activity, we irradiated a 1~m long wire, 0.25~mm diameter aiming for a total activity of 273~Bq at the irradiation date. This wire was then cut into 10~cm pieces and arranged into 2 sets of 4 wires with 2 spares. This choice increased the flexibility in the source activity, which could be varied by changing the number of wires in each bundle.

\subsection{Activity measurement}

We measured the activity of the two $^{56}$Co sources with an N-type coaxial high-purity germanium (HPGe) detector at LSM. The Ge crystal has a volume of 210 cm$^3$ corresponding to 50\% relative efficiency and a total background rate in the 40--2700 keV range of 170 counts/day, negligible compared to the counting rate of the sources. The measurement was performed immediately before the calibration data taking to reduce the uncertainty due to the relatively short half-life of $^{56}$Co. The main source of uncertainty in the measurement of the activity comes from the geometric efficiency, which is obtained with a {\sc Geant4}-based MC simulation. The accuracy of the MC itself is estimated as 2\%, derived by the comparison with a $^{152}$Eu calibration source. In addition, the uncertainty due to the geometrical shape of the sources is estimated as 10\%. Considering these uncertainties, the activity of the two $^{56}$Co sources (at the beginning of the CUPID-Mo calibration campaign) was measured as \{$50 \pm 5\,\text{(stat.+syst.)}$\}~Bq. This is compatible with the design activity of 51 Bq.

\section{Data analysis}
\label{data}

For this analysis we use the data collected from a 19 day $^{56}$Co calibration measurement. It consists of a total exposure of 0.21 kg-yr of LMO. The data processing is very similar to that of the \onbb analysis in \cite{CUPIDMo_0v,Bkg}. We use an optimal filter based analysis chain \cite{Gatti:1986}, both for LMOs and LDs, to select physics events and evaluate their amplitudes. In addition to triggered physics events, we acquire random triggered \emph{noise events}.

For the $^{56}$Co data we correct for thermal gain instabilities using the $\gamma$ peak at 2599 keV. 
The calibration is performed following the \onbb analysis methodology \cite{CUPIDMo_0v} fitting the $\gamma$ peaks at 846, 1238, 1771 and 2599 keV. A second order polynomial function (with zero intercept) defines the energy scale with respect to the fitted signal amplitude. This choice keeps the calibration as close as possible to that of our $0\nu\beta\beta$ decay analysis \cite{CUPIDMo_0v}, where four calibration peaks of similar energies were used. 
We select coincidences between detectors by defining the multiplicity ($\mathcal{M})$ of an event as the number of LMO detectors with a trigger and reconstructed energy above 40 keV, within a 10~ms window. 
Next, we remove pileup or other unphysical events, such as noise spikes, using pulse shape discrimination (PSD) cuts based on principal component analysis \cite{PCA}. Finally, we select $\beta/\gamma$ like events using the LD signals as described in detail in \cite{CUPIDMo_0v}.

\begin{figure*}
    \centering
    \includegraphics[width=0.9\textwidth]{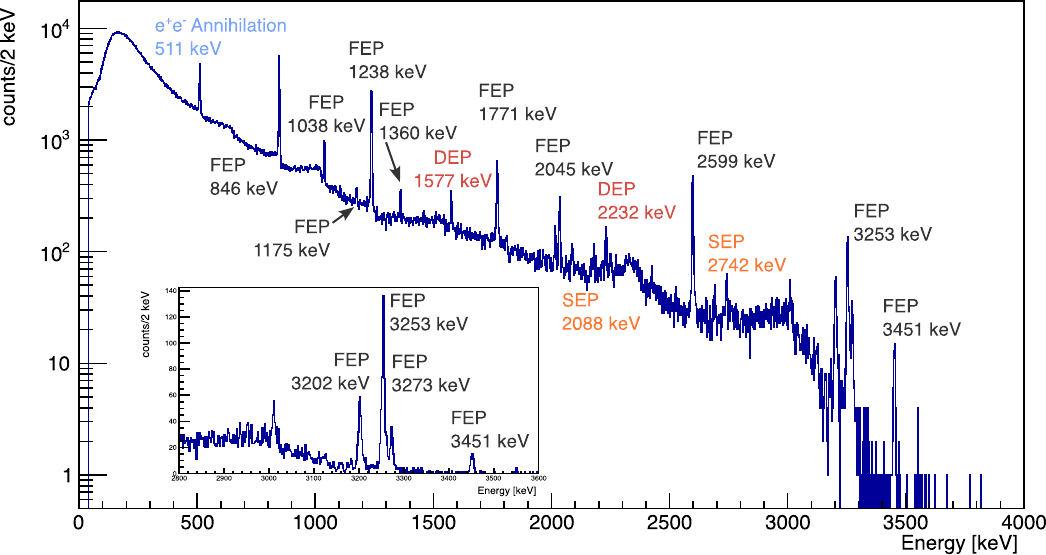}
    \caption{CUPID-Mo $^{56}$Co $\mathcal{M}_{1}$ data showing many $\gamma$ peaks from the source. The inset highlights the high energy $\gamma$ peaks in the range 2.8--3.6 MeV in linear scale.  The peaks used in the following analysis are labeled as follows: if the full energy of a $\gamma$ quanta is absorbed in a single detector the peak is labeled FEP (full energy peak); if the  $\gamma$ undergoes an (electron, positron) pair-creation event with subsequent annihilation of the positron and escape of one or both $\gamma's$, it is labeled as Single Escape Peak (SEP) or Double Escape Peak (DEP).}
    \label{M1}
\end{figure*}

\begin{figure*}
    \centering
    \includegraphics[width=0.9\textwidth,trim={0.5cm 0 0 1 cm},clip]{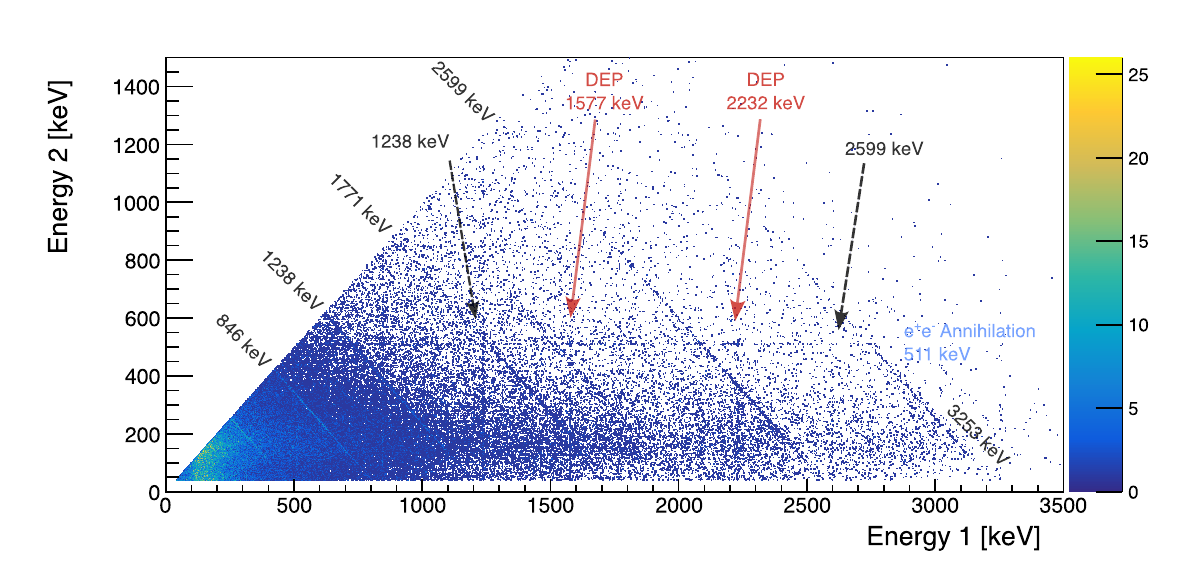}
    \caption{Two-dimensional energy distribution with $E_1 > E_2$ for CUPID-Mo $^{56}$Co $\mathcal{M}_2$ data. Diagonal lines correspond to the full energy from a $\gamma$ transition shared between two detectors.  The most intense transitions are labeled in the plot. 
  The horizontal line with $E_2=511$ keV corresponds to primary pair-production events with subsequent positron annihilation, where the full energy of a 511 keV $\gamma$ is absorbed in the secondary detector.  Faint vertical lines are visible in particular for the DEP signatures (red) with full or partial energy of the escaping 511 keV $\gamma$'s registered in a second detector. Observation of both escaping $\gamma$'s in $\mathcal{M}_2$ is disfavored both geometrically and by the large copper mass of the CUPID-Mo detector structure. Other notable vertical lines are due to $\gamma$ cascade type events (black dash dotted examples) with full energy of one of the $\gamma$'s absorbed in a single detector and assigned as $E_1$.} 
    \label{M2}
\end{figure*}

From this analysis we extract two data spectra used in this analysis, single crystal events tagged as $\beta/\gamma$ ($\mathcal{M}_{1}$) and two-crystal events ($\mathcal{M}_2$), where we extract the energies deposited in each detector $(E_1,E_2)$ sorted so $E_1>E_2$. We plot the $\mathcal{M}_{1}$ spectrum in Fig.~\ref{M1}. A large number of $\gamma$ peaks are observed in the range
$\sim$0.5--3.5 MeV and listed in Table~\rev{\ref{count_rates}} with several $\gamma$ peaks above 3 MeV highlighted in the inset in Fig.~\ref{M1}. 
Fig.~\ref{M2} shows the two-dimensional energy distribution for $\mathcal{M}_2$ events. We observe diagonal lines corresponding to the energy of a $\gamma$ shared between two detectors. We also note vertical lines in particular for DEP and $\gamma$ cascade type events and a horizontal line at 511 keV, for the escaping $\gamma$ from pair production and annihilation type events. 
We note though, that there is only a limited probability to observe the full energy of 511 keV $\gamma$'s in the DEP events. This is attributed to the detector geometry with a significant amount of copper surrounding each tower, which results in a prevalence of shared events with part of the energy of the 511 keV $\gamma$s deposited in copper and the other part in the LMO, where it is registered as $E_2$.

\begin{table}[]
  \centering
    \caption{Counting rates of $\gamma$ peaks observed in CUPID-Mo \Co $\mathcal{M}_1$ data. The type of peak is labeled where
    annihil. is the annihilation peak (511 keV), 
    FEPs are the full energy peaks and SEP/DEP are the single and double escape peaks. We point out the $846,1238, 1771, 2599$ keV peaks used for calibration and the 2599 keV peak used for stabilisation.} 
    \label{count_rates}
\begin{tabular}{c|c|c}
    Peak energy [keV] & Rate [counts/kg/day] & Type of peak  \\  \hline \hline
511 & $98 \pm 2 $ &  annihil.  \\ 
847 & $140 \pm 2 $ & FEP + cal.\\
1038 & $19 \pm 1 $ & FEP \\
1175 & $3.4 \pm 0.6 $ & FEP \\
1238 & $97 \pm 1 $ & FEP + cal. \\
1360 & $5.9 \pm 0.6 $ & FEP \\
1577 & $5.6 \pm 0.6 $ & DEP \\
1771 & $21 \pm 1 $ & FEP + cal. \\
2015 & $3.7 \pm 0.4 $ & FEP \\
2035 & $9.6 \pm 0.5 $ & FEP \\
2088 & $2.8 \pm 0.5 $ & SEP \\
2232 & $4.3 \pm 0.4 $ & DEP \\
2251 & $1.4 \pm 0.3 $ & DEP \\
2599 & $19 \pm 1 $ & FEP + cal. + stab.\\
2742 & $1.8 \pm 0.3 $ & SEP \\
3202 & $2.8 \pm 0.2 $ & FEP \\
3254 & $6.8 \pm 0.4 $ & FEP \\
3273 & $1.6 \pm 0.2 $ & FEP \\
3451 & $0.8 \pm 0.1 $ & FEP \\
\end{tabular}
\end{table}

\section{Detector response study}
\label{results}

\subsection{Fits of $\gamma$ peaks}
\label{gamma_lines}

We fit the $\gamma$ peaks to determine the energy resolution and bias in the energy scale. This is performed for all the main $\gamma$ peaks in $\mathcal{M}_{1}$ data. These fits are performed both separately for every channel, and for the summed spectra of all channels. 

We fit each peak to a model of a linear background with a Gaussian peak:
\begin{equation}
    f(E) = b + s\times (E-\mu) + N\times \mathcal{G}(E,\mu,\Delta E/2.355),
\end{equation}
where $b$ is the background level, $s$ the slope, $\mu$ the mean of the peak, $N$ the number of events, $\mathcal{G}$ a Gaussian with mean $\mu$ and standard deviation $\Delta E/2.355$, where $\Delta E$ is the full width half maximum energy resolution (FWHM). For some peaks two $\gamma$ peaks are present close in energy, in this case we use two Gaussian functions with equal resolution. 
In addition, for every channel we fit the distribution of \emph{noise events} to a Gaussian to extract the baseline resolution.
These fits are performed using a Bayesian binned maximum likelihood fit implemented with the Bayesian Analysis Toolkit (BAT) \cite{Caldwell:2009}. 
Our nominal fit uses a binning of 0.5 keV with a fit range of $\pm 20$ keV around the $\gamma$ peaks, with the binning, fit range and background shape being varied for systematic uncertainty studies (as discussed in Sect.~\ref{sub:BiasResolution}). 
 
The fits to each $\gamma$ peak in the summed (over all channels) data spectra are presented in \ref{Appendix:fits}. These fits show a single Gaussian is sufficient to describe the peak-shape of the summed spectra. 
From these fits we extract the posterior distribution of $N,\Delta E$ and the energy bias defined as 
\begin{equation}
E_{\text{bias}}=\mu-E_{\text{nom}},
\end{equation}
where $E_{\text{nom}}$ is the nominal peak energy from \cite{NDS:2011}. 
These distributions are fitted to Gaussians to extract the best fit values ($\hat{\Delta E},\hat{E}_{\text{bias}}$) and uncertainties.
 
The counting rates of all prominent $\gamma$ peaks are obtained from these fits and listed in Table \ref{count_rates}. 
Several $\gamma$ peaks above 2.5 MeV with relatively high counting rates demonstrate the suitability of this calibration source for $0\nu\beta\beta$ experiments utilizing isotopes with $Q_{\beta\beta}$-values above 2.615~MeV.

\subsection{Energy resolution and bias}
\label{sub:BiasResolution}
We first study the detector dependence of the energy response. 
For each channel we extract $E_{\text{bias}}$  and the energy resolution  $\Delta E$  for all the prominent $\gamma$ peaks listed in Table \ref{count_rates}. 
For \emph{noise events} events we estimate $\Delta E$ at fixed position. We fit for the energy dependence of the detector response using both this baseline resolution and selected $\gamma$ FEPs with sufficient statistics to be statistically observable ($N_{FEP}>3 \cdot\sigma_N$). The 2599 keV peak used for thermal gain stabilization and the 511 keV annihiliation peak are not considered, since these peaks could have a biased energy reconstruction and energy resolution.
 
The energy dependence of the resolution in LMO cryogenic calorimeters is not well known. Consequently, a phenomenological description is needed. In \cite{CUPIDMo_0v} two models were considered for the summed energy dependence of the resolution of all channels, anchored around the individual 2615 keV resolutions: a {\it sqrt} model defined as $\sqrt{p_0^2+p_1^2E}$, and a {\it linear} model defined as $p_0+p_1E$. Previously, the combined U/Th calibration data of all channels \cite{CUPIDMo_0v} strongly favored the {\it sqrt} model ($\chi^2/\mathrm{n.d.f.}=7.3/9$, 61\% probability), compared to the {\it linear} model ($\chi^2/\mathrm{n.d.f.}=49.6/9$, $1.3\times 10^{-5}$\% probability). 
 
\begin{figure}
    \centering
    \includegraphics[width=0.48\textwidth]{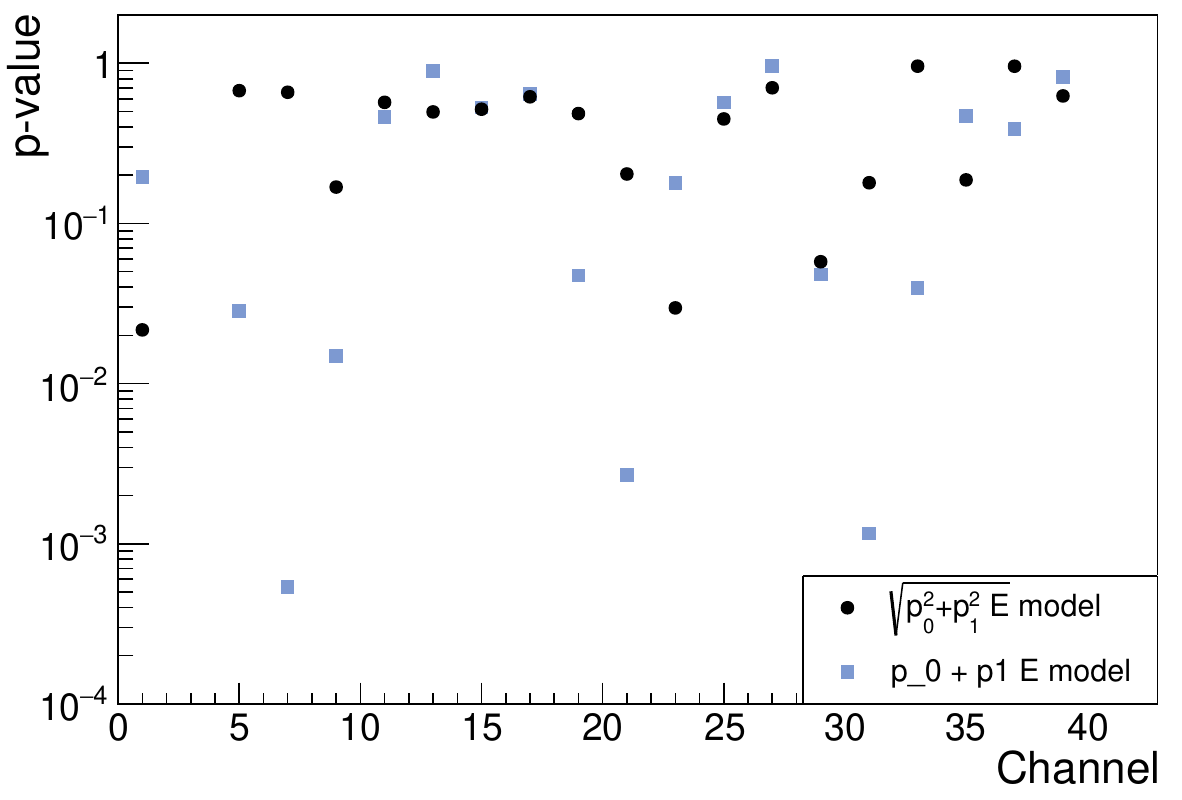}
    \caption{Goodness of fit probabilities obtained from the $\chi^2$ distribution, for the two considered resolution scaling models, evaluated for each LMO detector of CUPID-Mo.}
    \label{probs}
\end{figure}

Here, we fit the energy resolution of each channel to the  {\it sqrt} model and the {\it linear} model. For each fit we compute the $\chi^2$ and provide the corresponding p-value in Fig.~\ref{probs}.
We find the {\it sqrt} model generally describes the data better than the {\it linear} model. In particular 16 out of 19 channels have $p>10$\% for the {\it sqrt} model and the remaining channels have $p>1$\%, while only 11 out of 19 have $p>10$\%  for the {\it linear} model and several channels in particular those with the best statistics have a significantly smaller p-value of $\mathcal{O}$(0.1\%). 
This supports the choice to utilize this scaling function for \cite{CUPIDMo_0v} also on a per channel  analysis, even if a more extensive \Co calibration campaign would be desirable to obtain full discrimination between the models on a per channel basis for all detectors. In general, the number of phonons produced should be very large, and the resolution of a cryogenic calorimeter should not be dominated by statistical fluctuations of the phonons as information carriers.  However, the preference for this model could suggest the presence of additional Poisson processes limiting the resolution, such as charge trapping, long lived metastable states or being dominated by photon statistics related to the light emission and overall energy conservation. 
The latter is strongly disfavored as dominant cause for the resolution broadening in \lmo{} though, as the total collected light signal itself is smaller than the level of this resolution broadening and to our knowledge there is no observation or report of an anti-correlation between heat and light signals for \lmo{} detectors in the literature, requiring it to be a small sub-keV correction (see \cite{DPoda2021} and references therein).

\begin{figure}
    \centering
    \includegraphics[width=0.5\textwidth]{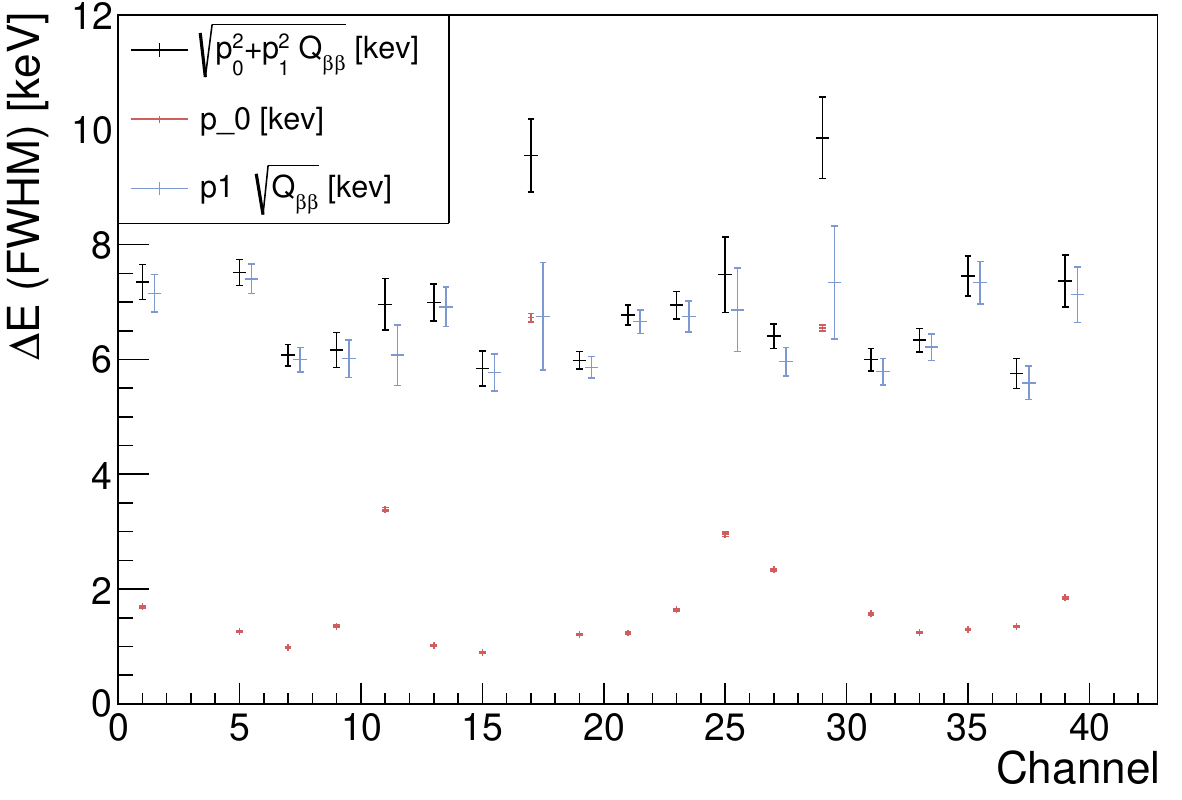}
    \caption{Energy resolution at $Q_{\beta\beta}$ for the preferred resolution scaling model $\sqrt{p_0^2+p_1^2E}$ for each LMO detector of CUPID-Mo with statistical uncertainty from the BAT fit. We decompose the fit (black) into the energy independent (red) and dependent contributions (cyan). }
    \label{ch_reso}
\end{figure}

Fig.~\ref{ch_reso} shows the energy resolution at $Q_{\beta\beta}$ for each channel (for the {\it sqrt} fit) including the energy independent ($p_0$) and dependent  ($p_1\sqrt{Q_{\beta\beta}}$) contributions. 
We observe that the energy dependent contribution is dominant and fairly constant between all the channels with a mean and spread of $\overline{p_1}\sqrt{Q_{\beta\beta}} = \left(6.5 \pm 0.6\right)~$keV.  
 
\begin{figure}
    \centering
    \includegraphics[width=0.48\textwidth]{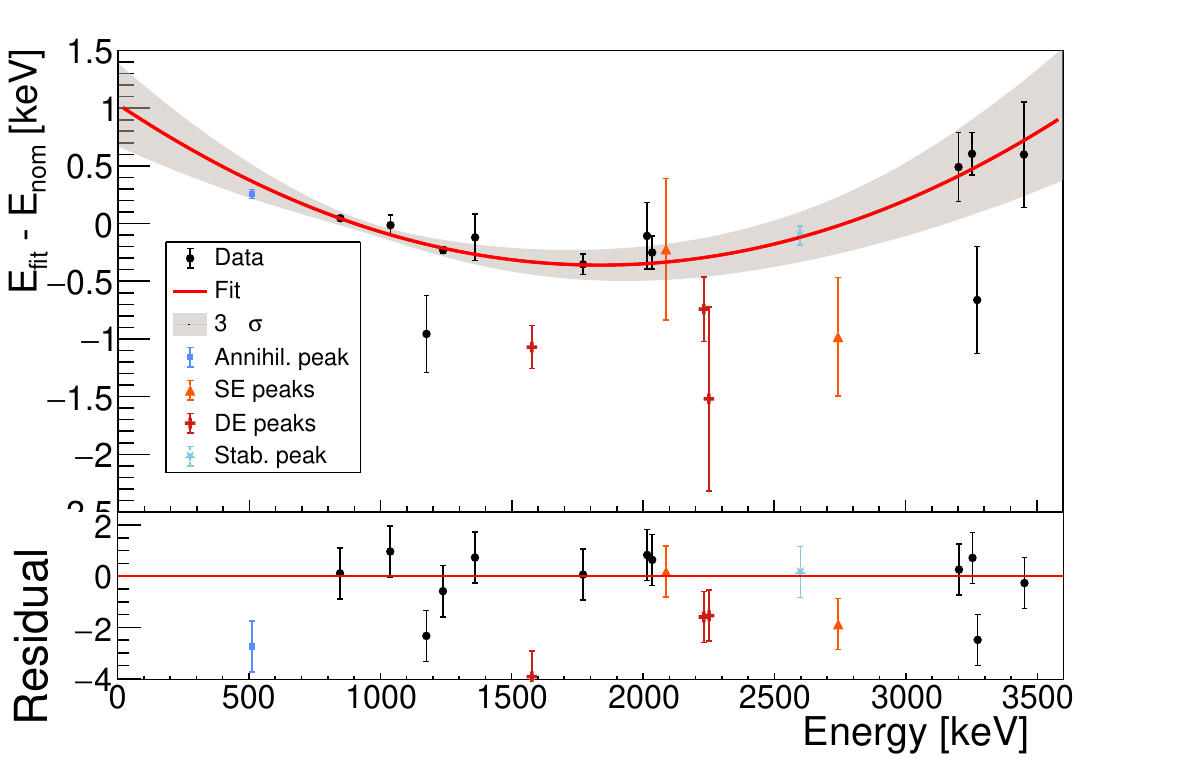}
    \caption{Energy scale bias, defined as fitted minus nominal energy as a function of energy in the CUPID-Mo $^{56}$Co calibration. The data (FEPs, black) are fitted to a second order polynomial, with the 3$\sigma$ credible band for this fit in gray. The residuals are defined as $\text{(data-fit)/uncertainty}$. The peak labeled as  
    Annihil.~is the 511 keV annihilation peak 
    and the one labeled as Stab.~corresponds to 2599 keV used for thermal gain stabilization. } 
    \label{bias}
\end{figure}

Next we study the global energy resolution and bias using the fits to the summed spectra. This is possible since the channel to channel variations are small and the peak shapes can be well described by a single Gaussian.
From the fits to the summed energy spectra we plot a graph of $E_{\text{bias}}$ and fit the FEPs from photoelectric absorption (black) to a second order polynomial (again using BAT), as shown in Fig.~\ref{bias}. 
As in the \onbb search this second order polynomial describes well the residual energy bias of the detectors and in particular validates the functional form for the FEP's in the 2.5--3.5 MeV range, representative of the region of interest. 
The fit has $\chi^2/\mathrm{n.d.f.} = 16.2/9$ (6.3\% probability) with a clear positive intercept of $\sim 1$ keV. 
This intercept represents a small deficiency in the calibration procedure, which becomes evident only with the full summed calibration statistics.  Determining this intercept at a detector level would require an order of magnitude larger exposure in future calibration measurements and is impractical for the \onbb search.

Finally, when looking at other event topologies, we observe that all fitted DEPs have a negative shift to the energy scale. 
This is discussed in detail in the next section.

\begin{figure}
    \centering
    \includegraphics[width=0.48\textwidth]{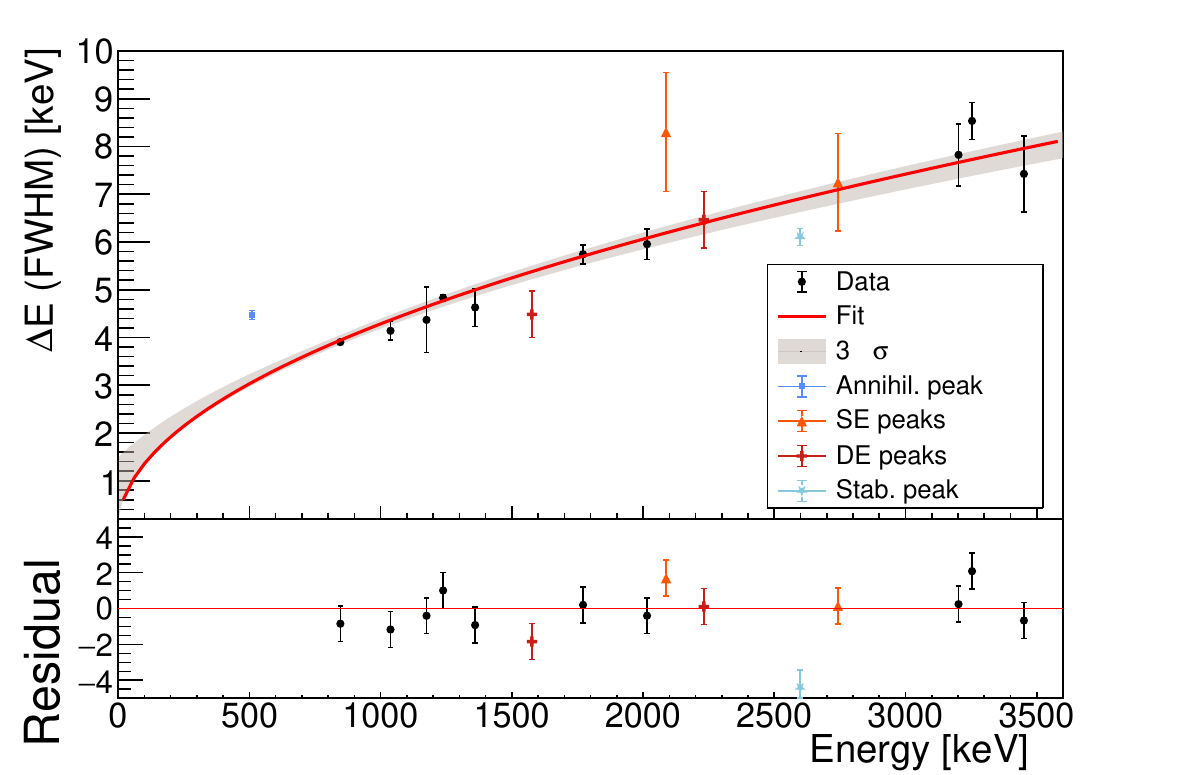}
    \caption{Energy resolution as a function of energy in the $^{56}$Co calibration of CUPID-Mo. The data are fitted to the model $\sqrt{p_0^2+p_1^2E}$.  We show FEPs used for the fit in black.  The resolution of the 511 keV peak, SEP, DEP and the peak used for thermal gain stabilization are not included in the fit. We also show the 3$\sigma$ credible bands for this fit and the residual defined as $\text{(data-fit)/uncertainty}$. We note that the annihilation peak shows a significant deviation, well beyond the 5$\sigma$ range shown for the residuals of the other peaks.}
    \label{reso}
\end{figure}

 To study the energy resolution we show a graph of its energy dependence in Fig.~\ref{reso}. 
For this global energy resolution assessment the baseline energy resolution is not well described by a single Gaussian due to detector -- detector variations and is not considered. 
We fit the energy resolution of the FEPs (black) with the {\it sqrt }  model  and plot the fit as well as the reconstructed resolutions for peaks with different event topologies (SEP, DEP). 
 This fit has a $\chi^2/\mathrm{n.d.f.}=10.1/8$ (25.8\% probability), 
 indicating that it describes the data well.
 From this fit we extract the posterior distribution of the energy resolution at $Q_{\beta\beta}$ and the mode and central 68\% c.i. of:
\begin{equation}
    \Delta E (\text{FWHM})= \{7.44\pm{0.08} \ \text{(stat.)} ^{+0.04}_{-0.07}  \ \text{(syst.)\}}~\mathrm{keV}.
\end{equation}
Systematic uncertainties are extracted for the three different categories: binning (0.25--1 keV), fit range ($\pm 15$ to  $\pm40$ keV), and background model considered in the peak fits: linear (M1), constant (M2), linear + smeared multi-Compton step under intense peaks (847~keV, 1038~keV, 1238~keV) otherwise linear background (M3), constant + smeared multi-Compton step under all FEPs (M4). 
The uncertainties are extracted as $0.68~\times$ maximum/minimum deviation in each category and added in quadrature. 
The resulting resolution is compatible with the value $\Delta E_{0\nu\beta\beta}= (7.4\pm 0.4)$~keV FWHM presented in \cite{CUPIDMo_0v} for the \onbb analysis of the entire CUPID-Mo background data. 
We note that a priori the energy resolution could vary as noise conditions are not perfectly stable in time. 
In addition, the energy resolution may also be affected by a different event rate for example via unrejected pileup events in the higher rate \Co data taking or through pulses contaminating the average noise power spectra affecting the optimal filter performance.
Nonetheless, the compatibility between the resolution of the \Co calibration and that of \cite{CUPIDMo_0v} suggests that these effects are minor corrections.
This is the first measurement of the energy resolution of cryogenic LMO calorimeters at the $^{100}$Mo $Q_{\beta\beta}$ value using $\gamma$-ray transitions with $E>Q_{\beta\beta}$.

For other event topologies, we observe that 
the annihilation peak has a larger energy resolution compared to the other $\gamma$ FEPs, possibly due to Doppler broadening or atomic binding energy \cite{dopler}. The stabilization peak reconstructs with ($0.8\pm0.2)\,\mathrm{keV}$ lower resolution. 
As this peak is used in a linear fit to estimate the gain-temperature (mean of the pretrace) trend and to ``stabilize'', i.e. to correct for this trend to minimize the peaks variance \cite{CUPID_Mo_instrument, Adams:2025Ana}, a certain bias of its resolution is expected. 
Both the SEP and DEP have a resolution compatible with the $\gamma$ FEPs within 2$\sigma$  showing no dependence on event topology within the acquired statistics. 
We repeat the resolution versus energy fit using only the $\gamma$ peaks below 2.7 MeV to test the stability of the extrapolation used in the \onbb analysis. The estimated resolution of $7.41^{+0.09}_{-0.10}\ \mathrm{(stat.)}\ ^{+0.07}_{-0.02}\ \mathrm{(syst.)}$ keV (FWHM) confirms that such an extrapolation from $\gamma$ peaks below the ROI robustly predicts the value at $Q_{\beta\beta}$.

Finally, we consider extending the fit model. While the {\it sqrt } model describes the data well overall, it has some possible minor deficiencies. In particular, it predicts a smaller than expected (1--2 keV) baseline resolution ($p_0$ term) with $p_0<0.9$ keV (90\% c.i.). 
It also slightly underestimates some of the high energy peaks, with residuals of 0.3, 2.3 and $-$0.6 $\sigma$ for the 3 highest energy $\gamma$ peaks. This could indicate a possible additional contribution to the energy resolution. 
A more complex model including a $\sqrt{E^2}$ term and therefore with a resolution scaling model of $\sqrt{p_0^2+p_1^2E+p_2^2E^2}$ obtains a mildly better goodness of fit $\chi^2/\mathrm{n.d.f.}=6.7/7$ (46\% probability). 
However, the present level of statistics remains insufficient to provide a clear distinction. 
Including the $\sqrt{E^2}$ term predicts an energy resolution at $Q_{\beta\beta}$ of $7.8^{+0.2}_{-0.3}$ keV FHWM, where  
the observed resolution difference between the {\it sqrt } model is comparable with the statistical uncertainty in the resolution presented in the \onbb search campaign in \cite{CUPIDMo_0v}. 
We hence believe that for the practical consideration in a \onbb search, which aims to optimize the background lifetime, this difference can be considered as a conservative systematic bound on the uncertainty of the resolution of cryogenic calorimetric LMO detectors with NTD readout at $Q_{\beta\beta}$. 
We conclude that the simpler {\it sqrt} model is sufficient to describe the energy resolution in the $^{100}$Mo ROI and allows to have a predictive power with reasonable statistical uncertainties for the \onbb ROI with significantly shorter calibration campaigns, thereby making it the practical choice for the \onbb search to maximize the lifetime.

\begin{figure*}
    \centering
    \includegraphics[width=0.98\textwidth]{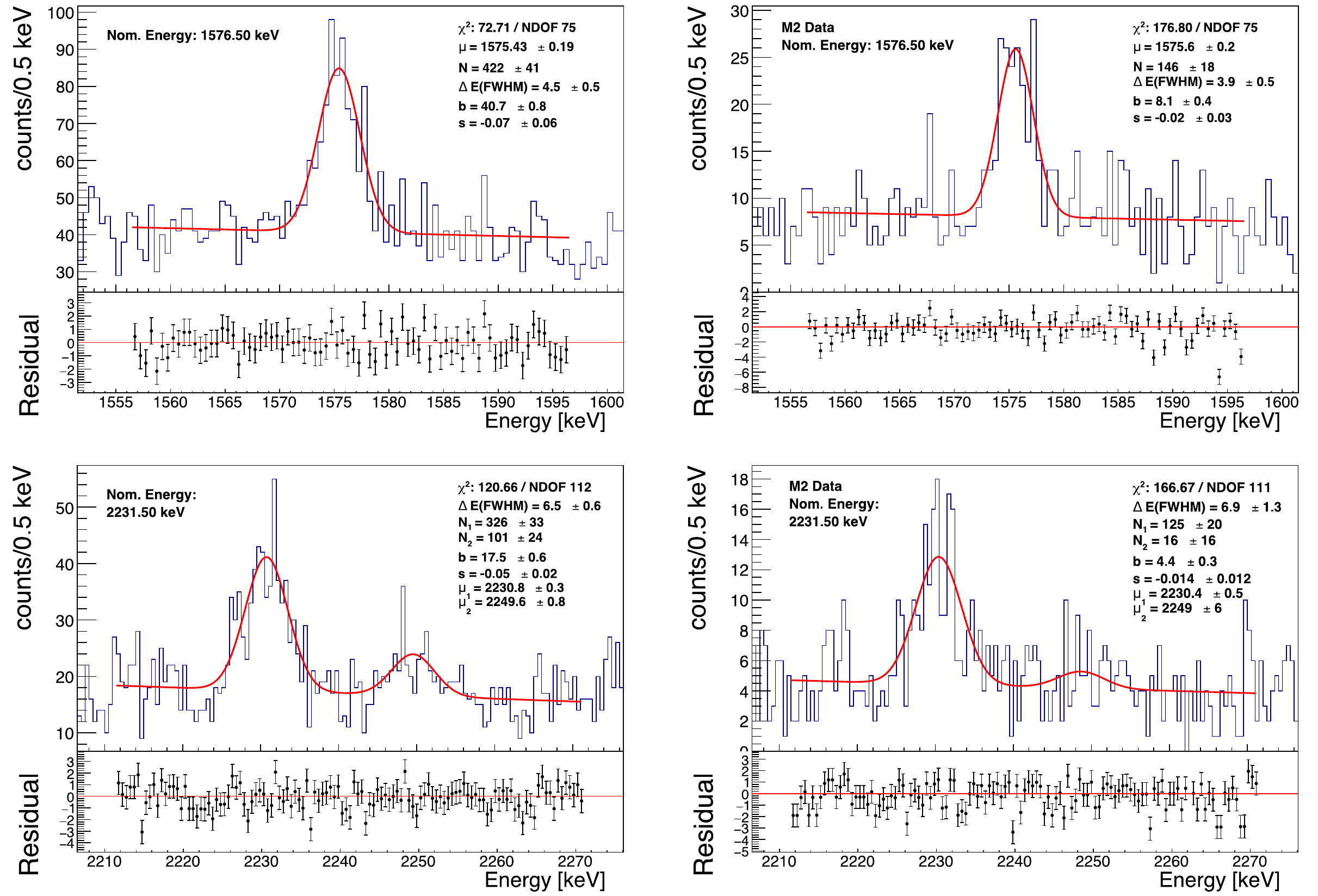}
    \caption{Fits of the DEPs at 1577 keV from the 2598 keV $\gamma$ (top row) and 2231 and 2251 keV DEPs from 3254 and 3274 keV $\gamma$'s (bottom). The plots on the left are a fit to $\mathcal{M}_1$ data which has higher statistics.  The plots on the right correspond to $\mathcal{M}_2$ data where the signal-to-background ratio is higher.}
    \label{escape_peaks}
\end{figure*}

\subsection{Escape peaks}
\label{escape}

To further study the observation of a significant and consistent negative bias in the energy reconstruction of DEPs, we enlarged our data sample: 
we studied these peaks in both $\mathcal{M}_1$ and in coincidence events between two detectors $\mathcal{M}_2$. 
We also performed an additional systematics study splitting our data into several distinct half-sets to understand if any channel/data characteristics could account for this effect. 
All these classes consistently showed a negative bias in the energy reconstruction of DEPs and we hence discuss the analysis of the $\mathcal{M}_2$ data and the statistical evidence for this difference in this section. 
We extract the energy distribution of the larger energy $E_1$ for $\mathcal{M}_2$ data, i.e. by projecting the distribution from Fig.~\ref{M2} onto the x-axis. 
We observe clearly the DEPs from the 2599 and 3254 keV $\gamma$'s.
This $\mathcal{M}_2$ selection has smaller signal statistics than $\mathcal{M}_1$, but a better signal purity, due to the additional constraint that at least one of the 511 keV $\gamma$'s in a DEP event interacts in a neighbor detector.
 Data of multiplicity 3 or higher are not considered due to very limited statistics. 
 The fits to the DEPs (both $\mathcal{M}_1$ and $\mathcal{M}_2$) are shown in Fig.~\ref{escape_peaks}.

\begin{figure}
    \centering
   \includegraphics[width=0.49\textwidth]{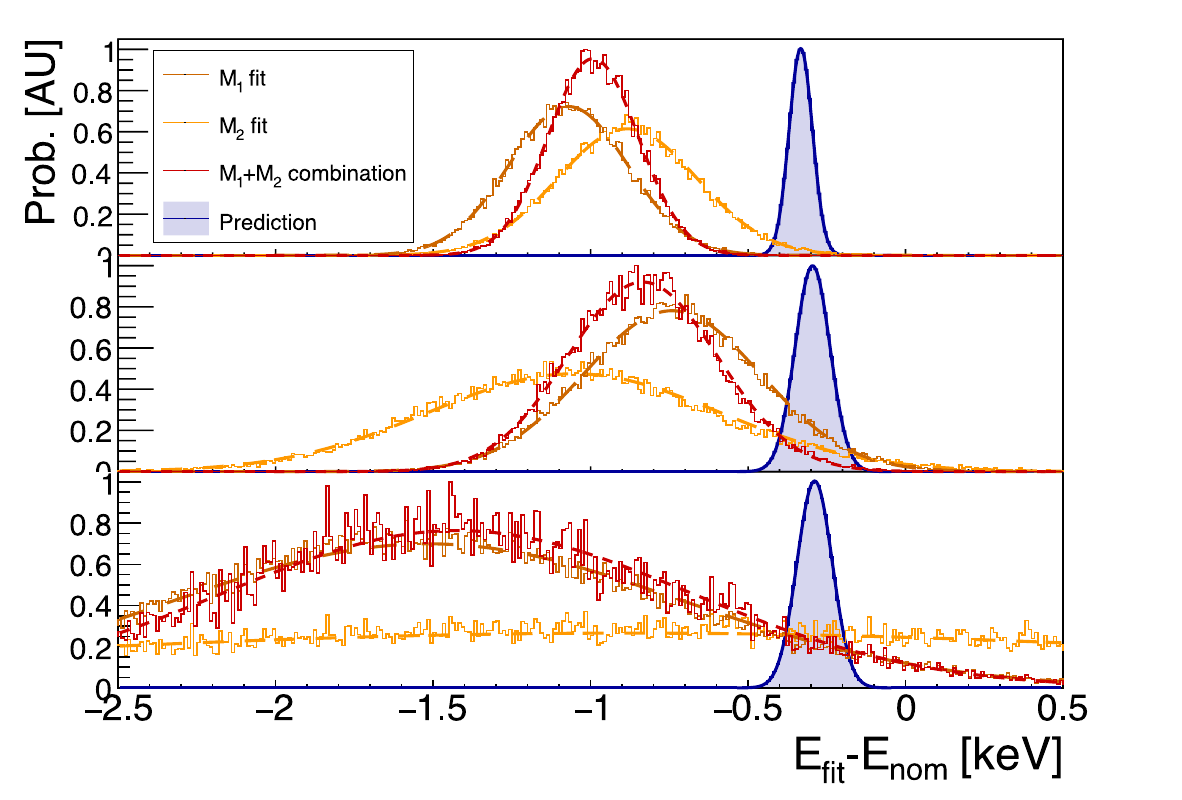}
    \caption{Energy bias for DEPs at 1576 (top), 2231 (middle) and 2251 keV (bottom). For each peak we show the posterior distributions for the fitted $-$ nominal energy for both $\mathcal{M}_1$ data (dark orange, long dashed) and $\mathcal{M}_2$ data (light orange, medium dashed).  We also show the combination of the $\mathcal{M}_1$ and $\mathcal{M}_2$ posteriors (red, short dashed) and the predicted bias obtained from the fits to FEPs (blue, solid). }
    \label{escape_bias}
\end{figure}

\begin{figure}
    \centering
    \includegraphics[width=0.48\textwidth]{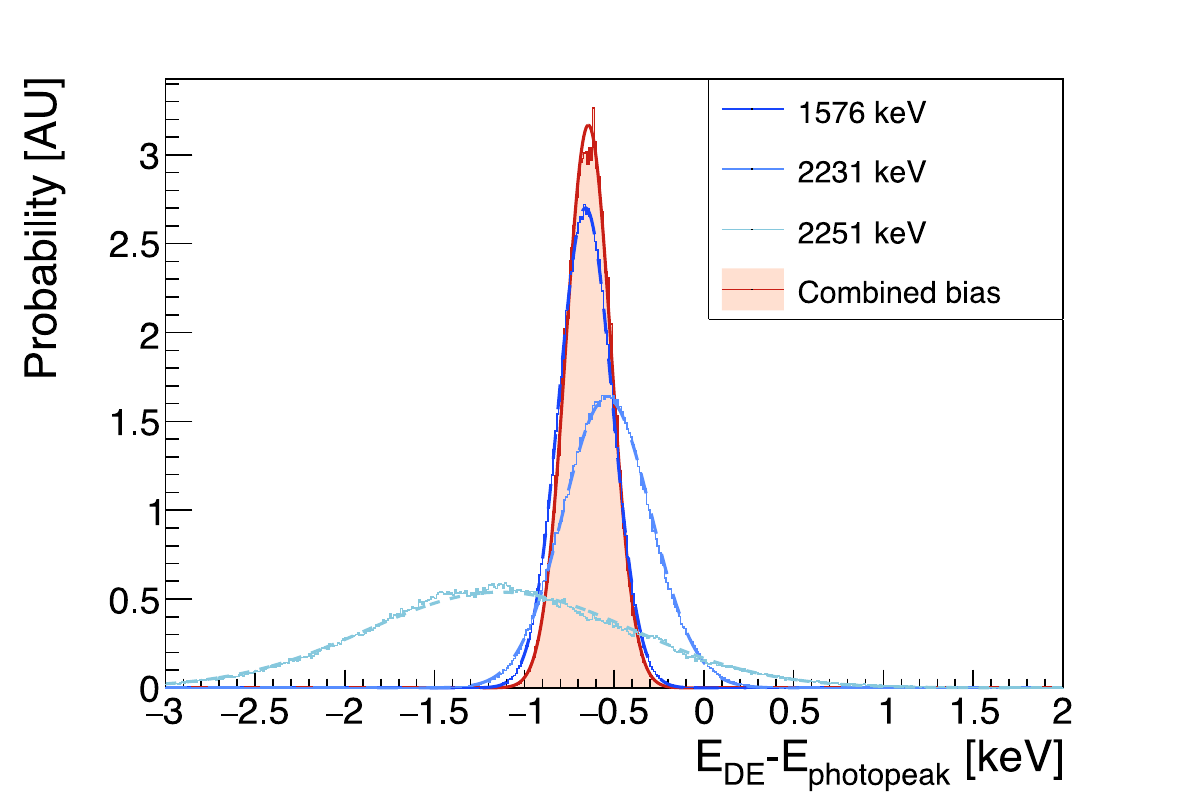}   \caption{Posterior distributions of the DEP $-$ FEP energy scale bias, for the three DEPs: 1576 keV (blue, long-dashed), 2231 keV (azure, medium-dashed), 2251 keV (cyan, short-dashed) and the multiplicatively combined posterior for all three peaks (orange, filled) from CUPID-Mo $^{56}$Co data.}
    \label{diff}
\end{figure}

We first extract the mean position $\mu$ and the energy bias $E_{\text{bias}}$. The posterior probability distributions of the energy bias are plotted in Fig.~\ref{escape_bias}, for the peaks at 1576~keV, 2231~keV and 2251~keV. 
In addition, we show the posterior distribution of the expected peak position obtained from the fit to FEPs described earlier. 
Since the bias obtained in $\mathcal{M}_1$ and $\mathcal{M}_2$ data is compatible (in all three cases), we combine the posteriors for each $\mathcal{M}_1$,  $\mathcal{M}_2$ pair. We fit the posterior distributions to Gaussians to extract the best fit values and uncertainties which are shown in Table \ref{bias_numbers}. 
We observe a clear negative bias in the energy scale for DEPs for each of the three escape peaks. 
To quantify this difference, we extract the posterior distribution on the DEP--FEP bias defined as 
\begin{equation}
E_{\text{DEP}-\text{FEP}} = E_{\text{bias}}^{\text{fit}}-E_{\text{bias}}^{\text{pred}}, 
\end{equation}
where $E_{\text{bias}}^{\text{fit}}$ is the value obtained from combining the $\mathcal{M}_1$ and $\mathcal{M}_2$ posteriors.
We extract the posterior distributions of this quantity for each of the three peaks in Fig.~\ref{diff}, we fit these distributions to Gaussians to obtain the best fit values and statistical uncertainties:
\begin{align}
    E_{\text{DEP}-\text{FEP}}(1576 \ \mathrm{keV}) &= (-0.67\pm 0.15) \ \mathrm{keV}, \\
        E_{\text{DEP}-\text{FEP}}(2231\ \mathrm{keV}) &= (-0.54\pm 0.25) \ \mathrm{keV}, \\    E_{\text{DEP}-\text{FEP}}(2251 \ \mathrm{keV}) &= (-1.15\pm 0.74) \ \mathrm{keV}.
\end{align}
\begin{table}[]
    \centering
    \caption{Energy bias values for $^{56}$Co escape peaks. We list the value for the fit to both $\mathcal{M}_1$ and $\mathcal{M}_2$ peaks, their combination and the prediction from $\gamma$ FEPs.}
    \begin{tabular}{c|c|c|c|c}
    $E_{\gamma}$ [keV]   &  \multicolumn{4}{c}{$E_{\text{bias}}$ [keV]} \\ \hline 
         & $\mathcal{M}_1$  & $\mathcal{M}_2$ &$\mathcal{M}_1+\mathcal{M}_2$ & Pred.  \\ \hline \hline
         1576  & $-1.1\pm 0.2$ & $-0.9\pm 0.2$ & $-1.0\pm 0.1$ & $-0.33\pm 0.04$ \\
         2231 & $-0.8 \pm 0.3$ & $-1.0\pm 0.5$ & $-0.8\pm 0.2$ & $-0.29\pm 0.06$ \\
         2251 & $-1.5\pm 0.8$ & $-0.9\pm 2.2$ & $-1.4\pm 0.7$ & $-0.28\pm 0.06$
    \end{tabular}
  
    \label{bias_numbers}
\end{table}
In each of the three cases a significant negative bias is found.
Since these three values are consistent we combine them (by multiplying the posterior distributions), assuming an energy independent shift to the energy scale in the range 1.5--2.5~MeV to obtain:
\begin{equation}
E_{\text{DEP}-\text{FEP}}= \{-0.65\pm 0.12 \, \mathrm{(stat.)} ^{+0.12}_{-0.13}\, \mathrm{(syst.)\}} \ \mathrm{keV}.
\end{equation} 
These results indicate a statistically significant ($\sim$4$\sigma$) shift to the energy scale of DEP events compared to FEPs. 
The systematic uncertainties are listed in Table \ref{tab:Systematics}. 
In addition to the systematic categories used for the resolution estimate at \Qbb one further background shape parametrization is used. The model M5 accounts for the fact that unlike FEPs, DEPs are not expected to sit on a faint multi-Compton $\gamma$ background with a maximum energy equal to the FEP, i.e. it uses a constant background + multi-Compton step convoluted with the resolution under all FEPs and a constant background under the DEPs. 
In the case of the 1038 keV peak the Compton edge of the intense 1238 keV $\gamma$ transition is included in the background shape of models M3--M5.  
 The systematic by data-characteristics (category) is computed from splitting the data into a set of 8 distinct half-sets by detector ID $\bmod\ 2$ (pseudo random), by count rate, by resolution, by position top/bottom. 
The systematic is computed from the pair of half-sets $S_{i,1},\ S_{i,2}$ showing the largest difference.
\begin{equation*}
\Delta E_{\mathrm{DEP-FEP}, S_i} = \mathrm{abs}(E_{\mathrm{DEP-FEP}, S_{i,1}}-E_{\mathrm{DEP-FEP}, S_{i,2}} ). 
\end{equation*}
The data in each of the two subsets are considered independent and we compute the systematic uncertainty as 
\begin{equation}
\sigma_{syst., S_i} = \pm 0.34 \times \left( \sqrt{(\Delta E_{\mathrm{DEP-FEP}, S_i})^2 - (\sqrt{\sigma_{S_{i,1}}^2 + \sigma_{S_{i,2}}^2})^2 }\right),
\end{equation}
where we subtract the statistical variation $\sigma_{S_{i,1|2}}$ from the observed difference between the two results for this pair

The final systematic uncertainty is computed as the quadrature sum of all the categories given in Table~\ref{tab:Systematics}. 
The fact that the pseudo random detector split dominates the contribution to the systematic uncertainty is considered as an indication that there seems to be no bias based on rate or detector performance in the analysis.
With this systematic outweighing other contributions like the choice of the fit model, we consider this result as conservative and note that  the statistical uncertainty alone corresponds to a 5$\sigma$ effect.  

\begin{table}[]
    \centering
    \caption{
    Categories of systematics and maximal deviations for the DEP energy reconstruction bias. The systematic uncertainty from  a repetition of the fit on distinct half-sets of the data dominates the uncertainty. The largest deviation was observed, not in an informed split (by event rate, detector resolution or position), but by a pseudo random split based on detector ID. See text for a detailed description of the categories and uncertainty treatment. } 
    \begin{tabular}{l| c | c | c | c}
   Category   & min ID & min syst. & max ID & max syst.  \\  
         \hline \hline
         Binning  & 0.375 kev/bin & \begin{tabular}{@{}c@{}} $-0.007$ \\ (1.1\%) \end{tabular} & 1 keV/bin  & \begin{tabular}{@{}c@{}} $0.006$ \\ (0.9\%) \end{tabular}\\
         Fit range & $\pm40$ keV & \begin{tabular}{@{}c@{}} $-0.006$ \\ (0.9\%) \end{tabular} & $\pm15$ keV & \begin{tabular}{@{}c@{}}  0.009 \\ (1.4\%) \end{tabular} \\
         Fit model & M5 & \begin{tabular}{@{}c@{}} $-0.04$ \\ (6\%) \end{tabular}&  M4 & \begin{tabular}{@{}c@{}}  $0.03$ \\ (4\%) \end{tabular} \\
         Data split & \begin{tabular}{@{}c@{}} pseudo rand. \\ ID $\bmod 2$ \end{tabular} & \multicolumn{3}{c}{$\pm0.12$ (18\%)} \\ \hline
         Total syst. & - & $-0.13 $ (19\%) & - & $0.12 $ (19\%)
    \end{tabular}
    \label{tab:Systematics}
\end{table}
         
A similar shift  was also found in \cite{Alduino:2016} for cryogenic TeO$_2$ calorimeters.
While a shift at the level of $\sim$1~keV does not strongly impact the sensitivity of the current experiments, it could become important for the discovery potential of future experiments, in particular when performing a fit to search for a $0\nu\beta\beta$ signal as in CUORE \cite{CUORE_PRL,CUORE1ton} rather than a counting analysis as in CUPID-Mo \cite{CUPIDMo_0v}. The explanation for this shift in energy is still unknown with several possibilities discussed in the next section.

 \indent We note that we performed a similar analysis for the energy resolution of the DEPs. 
There is a hint of a reduced energy resolution for the 1576 keV DEP ($\sim 3\sigma$ stat.). However, this is not confirmed by the 2231 and 2251 keV doublet, which shows a slightly larger than expected resolution and the combined statistical confidence drops well below the $3 \sigma$ level.

\section{Discussion}
\label{discuss}

\subsection{Event topology simulations}

Since we observed a tantalizing evidence for a small keV-scale energy shift in the energy reconstruction of DEP events in cryogenic LMO calorimeters, we performed additional event topology simulations. In the following we point out several differences that may contribute to the observed difference in the detector response.

For $\gamma$'s with energy $>\sim$1~MeV, the Compton scattering cross section is much higher than that of the photoelectric effect. In consequence such an event in a $\gamma$ FEP typically consists of energy depositions in several distinct ``sites'' within the detector. In these events, first one or more Compton scattering events occur reducing the $\gamma$ energy to the level at which the photoelectric effect cross section becomes larger. Then a final photoelectric effect interaction occurs. In comparison for DEP events, we expect a single interaction vertex producing an e$^{+}$e$^{-}$ pair. This localized topology is in principle more similar to $0\nu\beta\beta$ decay. However, the escape of both 511 keV $\gamma$'s is expected to bias the event position more to the surface as discussed in \cite{Comellato:2023}. Either difference in event position or in topology could cause a difference in the conversion and propagation of the kinetic energy from the initial interaction into the phonon signal measured with NTD Ge sensors.
 
\begin{figure*}
    \centering
    \includegraphics[width=0.49\textwidth]{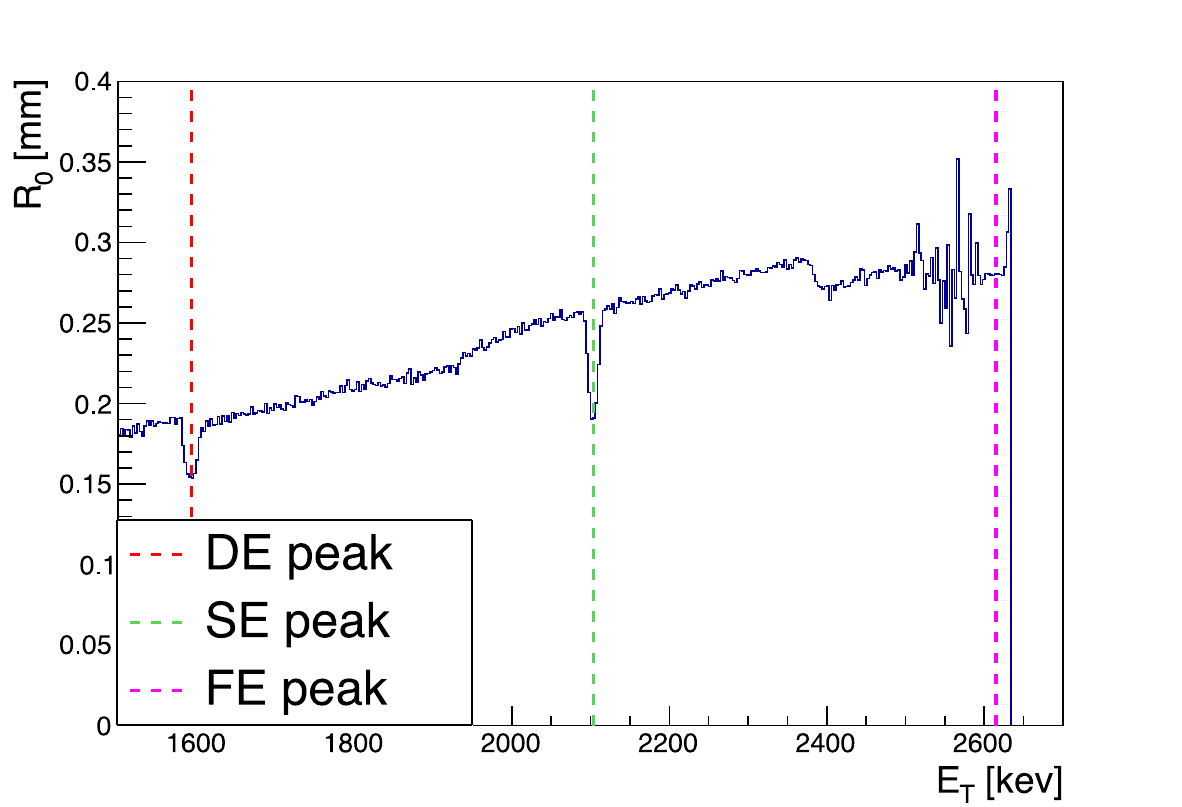}
    \includegraphics[width=0.49\textwidth]{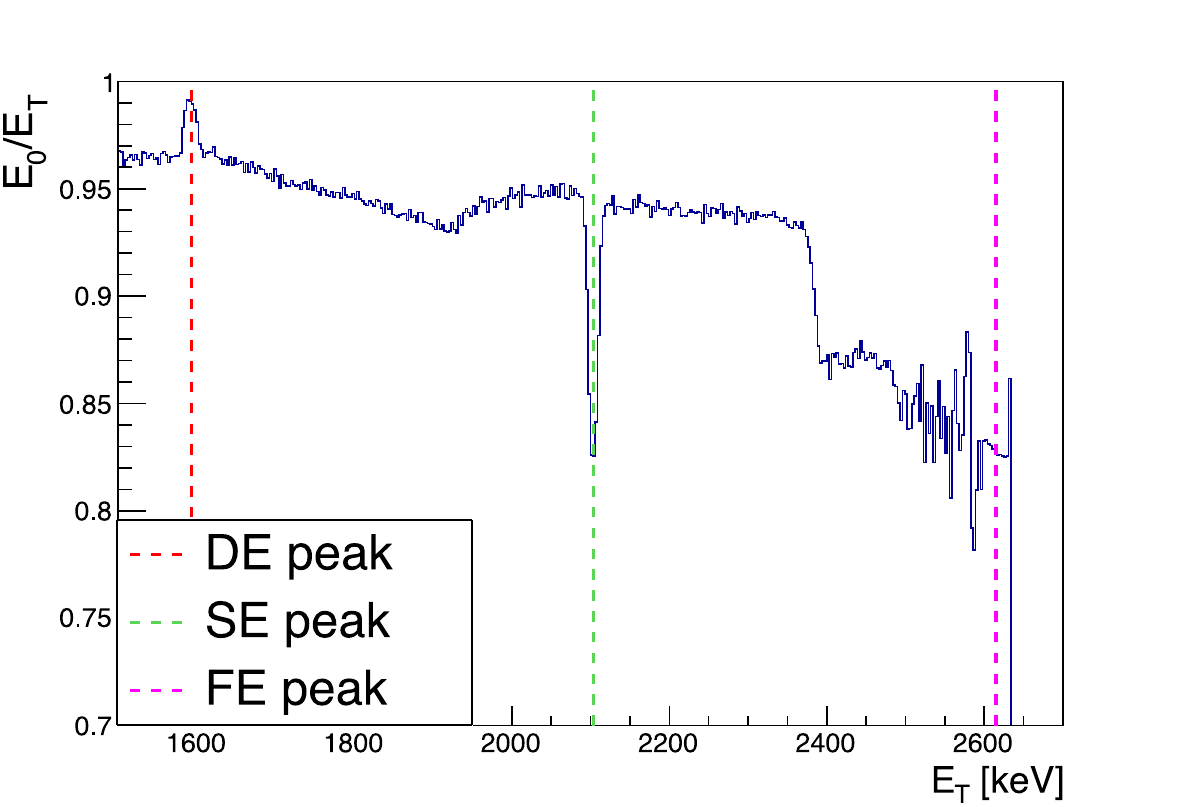}
    \caption{Distributions of variables describing the Geant4 MC $\gamma$ event topology, for generated 2615 keV $\gamma$ quanta. Left: The mean of the RMS size of the largest energy interaction ($R_0$) against the total deposited energy ($E_T)$ after energy resolution smearing. Right:~The mean of the fraction of energy deposited in the main site ($E_0/E_T)$ against the total deposited energy. The positions of the SEP, DEP and FEP are highlighted. The sparse statistics between the 2615 keV peak and its Compton edge results in somewhat larger fluctuations, in particular between 2500 -- 2610 keV.}
    \label{topology}
\end{figure*}

To investigate this difference in event topology, we hence perform simulations of the topology of energy deposition by $\gamma$ quanta, using {\sc Geant4}. We simulate 2615 keV $\gamma$ quanta impinging on an LMO bolometer. For each event, we search for electrons produced by photoelectric effect and Compton scattering, these define {\it interaction sites}. For each site we record the total deposited energy (including from secondary particles) and the energy deposit weighted mean position and the root mean square of the position. Not seeing a significant bias of DEP events towards a position close to the surface, we focus on two main variables to describe the event topology, the RMS size ($R_0$) and fraction of energy deposit of the largest energy interaction ($E_0/E_T)$ as a function of the total energy $(E_T)$. A purely single site event, like $0\nu\beta\beta$, would have 100\% of the energy deposited in the main site. The motivation for studying the RMS size of the main vertex is to understand if there is a difference induced by an event with two $\beta$ particles compared to one. 
We plot the mean of these two variables against the deposited energy in Fig.~\ref{topology}. We observe an expected increase in $R_0$ as a function of $E_T$, we see both the SEP and DEP have a slightly smaller $R_0$, due to the presence of two $\beta$ particles with lower energy. We also observe a general decrease in $E_0/E_T$ with $E_T$, the value of this variable is close to one for DEPs, and lower for SEPs and FEPs. 

The simulations emphasize that there is only a single interaction site with a smaller and denser initial charge cloud for DEP events compared to $\gamma$ FEP events. The FEP events in turn typically have one dominant Compton interaction followed by secondary interactions contributing $\mathcal{O}$(5\%) of the energy. 
It is conceivable that the charge density plays a role in several potential energy loss processes like charge trapping or scintillation and could alter the observed energy in the phonon detection process. 
We also note that a different detector response has been observed for the stopping of ions$/\alpha$ particles in several different types of cryogenic calorimeters \cite{Alduino:2016,CUORE1ton}, including those based on LMO crystals \cite{lumineu2017}. 
In contrast to the observed effect for DEP events, the energy for $\alpha$ events seems to be transferred more effectively into the phonon readout and $\alpha$ decays in \lmo typically reproduce at higher energy compared to $\gamma$ FEP events: for example in CUPID-Mo the 5.4 MeV peak from $^{210}$Po is reconstructed at $\sim$5.8~MeV \cite{CUPID_Mo_instrument}.
Further investigations studying the phonon propagation for single-site and multi-site events and measurements of potential position dependent effects are required in order to scrutinize these hypotheses.

\subsection{Other possible causes}

Another possible cause for an energy shift between FEPs and escape peaks would be a difference in response to $\beta^+$ compared to $\beta^-$ particles. In particular, if the positron annihilates before coming to rest we expect not all of its kinetic energy would be deposited in the detector. 
However, in this case we would expect 
the annihilation peak at 511 keV 
to have the opposite energy bias, which is not observed.

\section{Conclusion}

In this article we have presented the results of a calibration of the CUPID-Mo \onbb search experiment with \lmo scintillating cyrogenic calorimeters using a $^{56}$Co source. This source produces several $\gamma$-ray transitions with energy above the $^{100}$Mo $Q_{\beta\beta}$ value of 3034 keV. 
We investigated the method of estimating the energy scale and resolution at $Q_{\beta\beta}$. 
We confirm that the energy and resolution scaling functions used for the $0\nu\beta\beta$ analysis in CUPID-Mo accurately describe the detector response until after the $^{100}$Mo ROI at the level of the statistical uncertainties of the \onbb analysis. 
We find that the extrapolation of the energy resolution from $\gamma$ peaks below 2.7~MeV robustly covers the expected value at the  $Q_{\beta\beta}$ value. 
In addition we study the detector response for observable pair-production double escape peaks within the 1.6 -- 2.2~MeV range. 
We find evidence that the DEP position is slightly shifted by $E_{\text{DEP}-\text{FEP}} =(-0.65\pm 0.18)$ keV compared to FEPs. We note that the topology of the $0\nu\beta\beta$-decay events in terms of charge density at the interaction site is expected to closely resemble the DEPs,  but that DEPs are expected to measure the detector response for more surface like events. 
As the origin of this discrepancy is not fully identified we recommend to treat the observed shift as a systematic uncertainty in future $0\nu\beta\beta$ searches with cryogenic \lmo detectors instrumented with NTDs, like CROSS~\cite{Auguste:2026} and CUPID~\cite{CUPID:2025} and more generally to study this effect in cryogenic calorimeters with different absorbers and readout technologies.  
We note that neither the observed shift for DEP events, nor the extended resolution scaling function with an additional $\sqrt{E^2}$ term affects the CUPID-Mo $0\nu\beta\beta$ decay analysis results \cite{CUPIDMo_0v}, where no events were observed in a $\pm$50 keV region around $Q_{\beta\beta}$. 
Based on the indicated difference in the simulated event topology, in particular in terms of the radius of the initial charge cloud and charge density, for $\gamma$ FEPs and DEPs, we plan for dedicated future studies to understand if these differences can cause the observed energy shift in \lmo based cryogenic detectors.

\section{Acknowledgments}

This work has been performed in the framework of the CUPID-1 (ANR-21-CE31-0014) and LUMINEU programs, funded by the Agence Nationale de la Recherche (ANR, France).
We acknowledge also the support of the P2IO LabEx (ANR-10-LABX0038) in the framework ``Investissements d'Avenir'' (ANR-11-IDEX-0003-01  Project ``BSM-nu'') managed by ANR, France.

We would like to thank the Modane Underground Laboratory and its staff for support through underground space, logistical and technical services. LSM operations are supported by the CNRS, with underground access facilitated by the Société Française du Tunnel Routier du Fréjus. 
We thank the mechanical workshops of LAL (now IJCLab) for the detector holders fabrication and CEA/SPEC for their valuable contribution in the detector conception. 
The help of the technical staff of the other participant laboratories is gratefully acknowledged. 
F.A.D., V.V.K., V.I.T. and M.M.Z. were supported in part 
by the National Academy of Sciences of Ukraine in the framework of the project ``Development of bolometric experiments for the search for double beta decay'', grant number 0121U111684. 
A.S.B., S.I.K., I.M.M., V.N.S. and V.I.U. were supported by the Russian Science Foundation under grant No. 18-12-00003. Additionally the work is supported by the Istituto Nazionale di Fisica Nucleare (INFN) and by the EU Horizon2020 research and innovation program under the Marie Sklodowska-Curie Grant Agreement No. 754496. 
This work is also based on support by the US Department of Energy (DOE) Office of Science under Contract Nos. DE-AC02-05CH11231, and by the DOE Office of Science, Office of Nuclear Physics under Contract Nos. DE-FG02-08ER41551, DE-SC0011091. This research used resources of the National Energy Research Scientific Computing Center (NERSC) and the IN2P3 Computing Centre.
This work makes use of the {\it Diana} data analysis software and the background model based on JAGS,  developed by the CUORICINO, CUORE, LUCIFER, and CUPID-0 Collaborations. 
Russian and Ukrainian scientists have given and give crucial contributions to CUPID-Mo. For this reason, the CUPID-Mo collaboration is particularly sensitive to the current situation in Ukraine. 
The position of the collaboration leadership on this matter, approved by majority, is expressed at  
\scriptsize{ \url{https://a2c.ijclab.in2p3.fr/en/a2c-home-en/assd-home-en/assd-cross/#statement}}. \\
\normalsize 
The majority of the work described here was completed before February 24, 2022. 

\bibliographystyle{spphys}       
\bibliography{bib}

\clearpage
\appendix

\section{Fits to $\gamma$ FEPs}
\label{Appendix:fits}

\begin{figure*}[htbp]
    \centering
    \includegraphics[width = 0.98\textwidth]{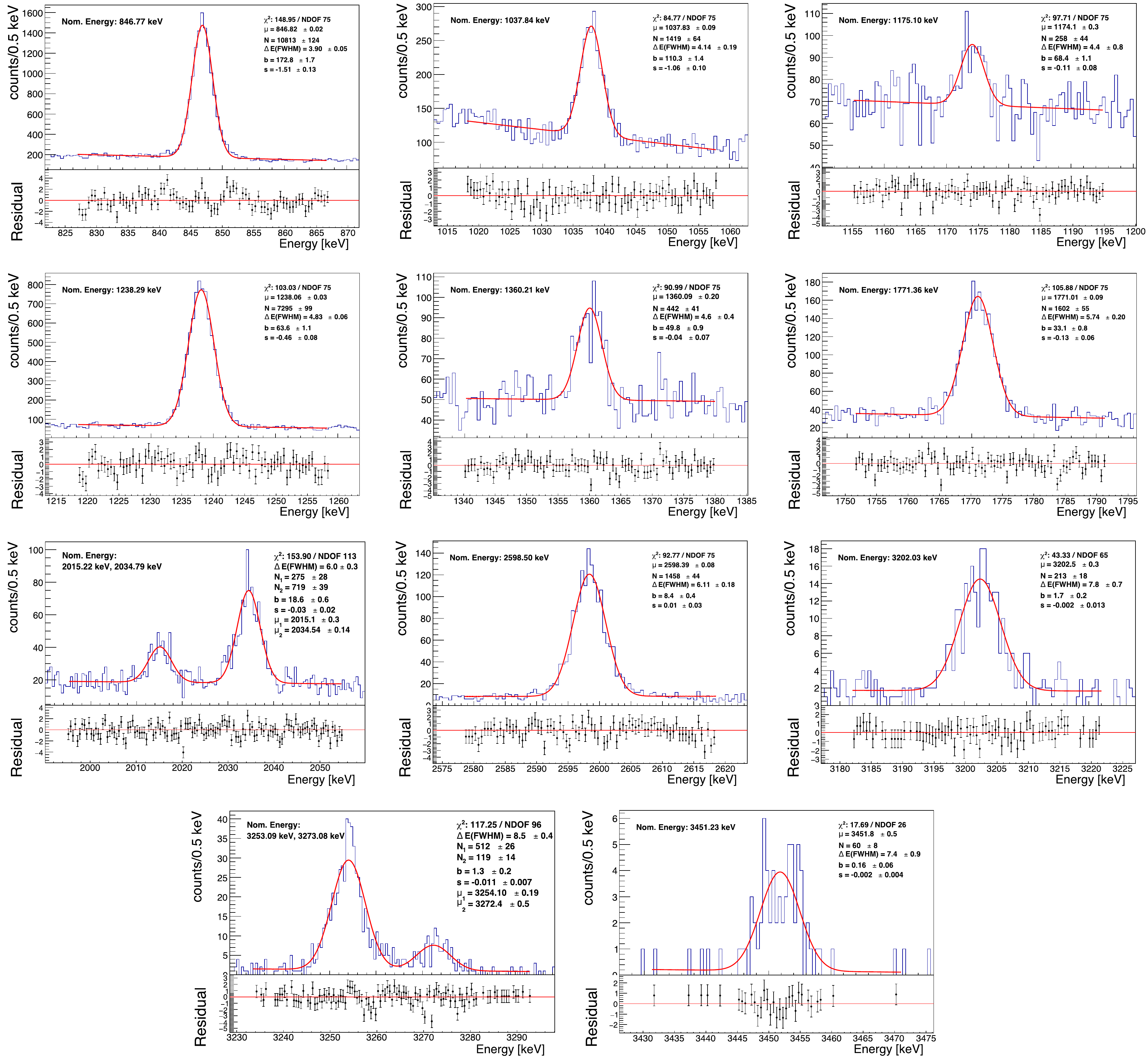}
    \caption{Fits of the most prominent $\gamma$ FEPs in the $\mathcal{M}_1$ data listed by nominal $\gamma$ energy. All fits are performed as Bayesian maximum likelihood fits and the $\chi^2/\mathrm{n.d.f.}$ is computed a posteriori for information only and are subject to some deficiencies in particular for the high energy peaks with low counts/bin. We also show the residuals defined as ($\text{data}-\text{fit})/\text{uncertainty}$.  }
    \label{fits}
\end{figure*}

We show in Fig.~\ref{fits} the fits to each of the $\gamma$ FEPs used to extract the energy resolution and bias. We note that some deficiencies in particular for the lower energy, high statistics peaks (846.77 keV and 1238.29 keV) are apparent in the goodness of fit of the standard single Gaussian fit model. 
These peaks would benefit from a further refining of the peak fit model from a single Gaussian to a more complex model as used for example by CUORE \cite{Adams:2025Sci, Adams:2025Ana}. 
However, at higher energy the channel and noise dependent differences to the resolution become less important and the fit convergence for a more complex peak description is poor. The 1037.84 keV peak shows minor remaining residuals from the Compton edge of the 1238.29 keV peak on its left-hand background. The goodness of fit improves from $\chi^2/\mathrm{n.d.f.} = 84.8/75$ to a $\chi^2/\mathrm{n.d.f.} = 77.5/74$, when including the Compton edge in the background shape, see systematics evaluation. 
\end{document}

%% file: commands.tex
\newcommand{\M}{$\mathcal{M}$}
\newcommand{\onbb}{$0\nu\beta\beta$\xspace}
\newcommand{\nnbb}{$2\nu\beta\beta$\xspace}
\newcommand{\DBD}{0$\nu$DBD\xspace}
\newcommand{\thalf}{$T_{1/2}^{0\nu}$}
\newcommand{\Qbb}{$Q_{\beta\beta}$\xspace}
\newcommand{\mbb}{$m_{\beta\beta}$\xspace}
\newcommand{\natlmo}{Li$_2$MoO$_4$\xspace}
\newcommand{\LMO}{Li$_{2}${}$^{100}$MoO$_4$\xspace}
\newcommand{\lmo}{Li$_2$MoO$_4$\xspace}
\newcommand{\enrLMO}{Li$_{2}${}$^{100}$MoO$_4$\xspace}
\newcommand{\rly}{RLY\xspace}
\newcommand{\ZS}{ZnSe\xspace}
\newcommand{\enrZS}{Zn$^{82}$Se\xspace}
\newcommand{\teo}{TeO$_2$\xspace}
\newcommand{\ntd}{NTD\xspace}

\newcommand{\edw}{EDELWEISS\xspace}
\newcommand{\cuore}{CUORE\xspace}
\newcommand{\cupid}{CUPID\xspace}
\newcommand{\cupido}{CUPID-0\xspace}
\newcommand{\cupidmo}{CUPID-Mo\xspace}

\newcommand\todo[1]{\textcolor{red}{#1}}
\newcommand\edit[1]{\textcolor{blue}{#1}}
\newcommand\rev[1]{\textcolor{purple}{#1}}

\newcommand{\Mo}{$^{100}$Mo\xspace}
\newcommand{\Te}{$^{130}$Te\xspace}
\newcommand{\Se}{$^{82}$Se\xspace}
\newcommand{\TL}{$^{208}\mathrm{Tl}$\xspace}
\newcommand{\Co}{$^{56}\mathrm{Co}$\xspace}
\newcommand{\KF}{$^{40}\mathrm{K}$\xspace}
\newcommand{\K}{$^{40}\mathrm{K}$\xspace}
\newcommand{\THO}{$^{232}\mathrm{Th}$\xspace}
\newcommand{\UR}{$^{238}\mathrm{Ur}$\xspace}
\newcommand{\RA}{$^{226}\mathrm{Ra}$\xspace}
\newcommand{\PO}{$^{210}\mathrm{Po}$\xspace}
\newcommand{\PB}{$^{210}\mathrm{Pb}$\xspace}
\newcommand{\FE}{$^{55}\mathrm{Fe}$\xspace}
\newcommand{\MN}{$^{55}\mathrm{Mn}$\xspace}
\newcommand{\BI}{$^{214}\mathrm{Bi}$\xspace}
\newcommand{\PT}{$^{190}\mathrm{Pt}$\xspace}

\providecommand*{\un}[1]{\ensuremath{\mathrm{~#1}}}
\newcommand\lword[1]{\leavevmode\nobreak\hskip0pt plus\linewidth\penalty50\hskip0pt plus-\linewidth\nobreak{#1}}

\newcommand{\al}{$\alpha$\xspace}
\newcommand{\be}{$\beta$\xspace}
\newcommand{\ga}{$\gamma$\xspace}
\newcommand{\BEGA}{$\beta/\gamma$\xspace}
\newcommand{\xr}{X-ray\xspace}
\newcommand{\ky}{kg$\times$yr\xspace}
\newcommand{\cpdkk}{\un{cpd/keV/kg}\xspace}
\newcommand{\ckky}{counts$/($keV$\times$kg$\times$yr$)$\xspace}
\newcommand{\ctsper}{counts$/($keV$\cdot$kg$\cdot$yr$)$\xspace}

\hyphenation{qua-drat-ic}
\hyphenation{con-se-quent-ly}
\hyphenation{con-stant}